\documentclass[aps,prfluids,onecolumn,11pt,tightenlines,superscriptaddress,longbibliography]{revtex4-2}
\usepackage{amsmath,amssymb,amsfonts,bm,multirow,siunitx,array}
\usepackage[dvipsnames]{xcolor}
\usepackage{graphicx}
\usepackage{booktabs}
\setcitestyle{authoryear,round}
\usepackage[colorlinks=true,linkcolor=blue,citecolor=blue,urlcolor=blue]{hyperref}
\newcommand{\Wu}{W^{\mathrm{u}}}
\newcommand{\Ws}{W^{\mathrm{s}}}
\providecommand{\Rey}{\mbox{\textit{Re}}}
\providecommand{\Pran}{\mbox{\textit{Pr}}}

\newcommand{\utau}{u_\tau}

\newcommand{\UT}{U_T}

\newcommand{\UU}{U_U}
\newcommand{\Ret}{\Rey_\tau}

\newcommand{\cf}{c_f}
\newcommand{\CT}{C_T}
\newcommand{\CU}{C_U}

\begin{document}
\title{The celerity of footprints as a probe of wall turbulence. \\
Reattachment across scales}
\author{M. Miozzi}
\email{massimo.miozzi@cnr.it}
\affiliation{INM-CNR, Institute of Marine Engineering, National Research Council, Via di Vallerano 139, 00128 Rome, Italy}

\begin{abstract}
Because of the no-slip condition, a wall footprint, such as that recorded by time-resolved temperature-sensitive paint, cannot move by local advection: its pattern celerity must be set elsewhere, above the wall. We use this celerity to probe, scale by scale, the turbulent boundary layer over a backward-facing ramp in water, and ask what a wall image can reveal about the flow upstream and downstream of the ramp. Upstream of the ramp, in the attached flow, the thermal celerity combined with the Prandtl factor of a constant-flux wall gives a stress-pattern coefficient close to ten, which on the mean velocity profile places the finer scales within the near-wall cycle, as in a turbulent channel. Downstream, each scale has its own reattachment, marked by a zero of its celerity that moves upstream as the wavelength grows. As the scale vanishes, these zeros converge to the reattachment measured next to the wall by particle tracking, within a few tenths of a millimetre. Each scale behaves as if it followed the mean flow velocity averaged over an effective depth that grows with its wavelength, so that, given the mean flow, each band can be placed at its own distance from the wall. In this framework the classical criteria of separation, applied to the celerity of each scale instead of the wall stress, acquire a scale-dependent meaning: its zero, the critical points and manifolds of its topology, its divergence, which gives the mean rate at which the fluid is drawn towards the wall or pushed away from it, and the Lagrangian line along which this rate accumulates can all be read from the wall image, band by band. Stacked by depth, the bands give a quasi-three-dimensional representation of reattachment, one layer per scale. \end{abstract}

\maketitle

\section{Introduction}\label{sec:intro}

Surface techniques such as temperature- and pressure-sensitive paint (TSP, PSP, \citealp{liu2021a}) give images of a scalar over a whole wall, often where the flow above cannot be measured. What such an image shows is a footprint: the imprint left at the wall by the structures of the near-wall flow, in the stress, in the pressure or, on a heated wall, in the temperature. The fluid in contact with the wall is at rest, so the footprint is not carried along by it; its pattern moves because the structures that write it move, above the wall. A time sequence of wall images therefore carries information on the flow away from the wall, through the celerity of the pattern. This work asks what that celerity, resolved by scale, can tell about the flow, and in particular about separation and reattachment.

In an attached, canonical flow this measure has been calibrated. The classical sensor relation ties the celerity $\UU$ of the stress pattern to the friction velocity $\utau$,
\begin{equation}
  \utau = \UU / \CU ,
  \label{eq:closure}
\end{equation}
where, in a different order, the coefficient can be seen as $\CU = \UU/\utau = U_U^+$, i.e. the celerity in wall units. A superscript $^+$ denotes wall units, velocities scaled by $\utau$ and lengths by the viscous length $\ell_\nu = \nu/\utau$, with $\nu$ the kinematic viscosity. Its classical value is $\CU \approx 10$ \citep{eckelmann1974,kim1993}. On a direct numerical simulation of a turbulent channel, \citet{miozzi2026part1} tracked the stress pattern scale by scale and found the same value, nearly flat over the resolved scales. A disturbance travelling at a given celerity is associated with its \emph{critical layer}, the height at which the mean velocity equals that celerity \citep{mckeon2010critical}. The mean velocity profile therefore acts as a lookup table from celerity to height: entered with $U^+ = \CU \approx 10$, it places the pattern at $y^+ = 13$--$15$, in the near-wall cycle, its \emph{advection height}. The conversion holds where the profile is known and monotonic, as in the channel or in an attached boundary layer. On a heated wall the image records temperature, not stress: it gives the celerity of the thermal footprint, the \emph{thermal celerity} $\UT$, while the sensor relation and the lookup table need that of the stress pattern, $\UU$. Passing from one to the other requires a factor, discussed in \S\ref{sec:thermal}.

Where the flow separates, the profile is neither canonical nor monotonic, and what the wall can say about the flow above becomes the question that the criteria of separation have answered in turn. Over the development of the theory of separated flows, the criteria that identify the manifolds of separation and reattachment ($\Wu$ and $\Ws$, unstable and stable respectively) evolved from a single point in 2D to a surface in 3D, moving from the wall into the flow and from the topology of limiting streamlines to the deformation of material surfaces.
\citet{prandtl1904} first placed steady two-dimensional separation where the wall stress vanishes.
\citet{lighthill1963} described three-dimensional separation through the topology of the skin-friction lines, and reattachment as the same object in reversed time; the critical points of that topology and the rules their numbers obey were classified by \citet{tobak1982} and \citet{chong1990}, and are reviewed for separated flows by \citet{delery2013}. These descriptions rest on wall quantities, and in unsteady flows the vanishing of the wall stress no longer marks separation. \citet{haller2004exact} defined unsteady separation in two dimensions through the material line that the flow repels from the wall; \citet{surana2006, surana2008exact} extended this exact theory to three-dimensional flows, steady and unsteady, and the theory of material spikes \citep{serra2018exact, serra2020material, santhosh2023spike} follows that surface into the flow. \citet{sadr2024turbulent} brought the repulsion rate back to the wall: at short times it reduces to the divergence of the wall stress, and its mean is found to peak upstream of the mean separation. Along this chain, the wall stress supplies the topology and the instantaneous rate while the spikes live above the wall, at heights that the theory reaches only through the velocity field: a wall measurement was not expected to say anything there.

The criteria of this chain were proposed in separate frameworks, steady and unsteady, two- and three-dimensional, Eulerian and Lagrangian, each for its own class of flows, and they are seldom set side by side; reconstructing the links between them, and ordering them by what they need from the flow, is a first step of this work. 

All these criteria were formulated for separation, and each applies to reattachment through time reversal \citep{lighthill1963,surana2006,haller2004exact}: reversing time turns the unstable manifold $\Wu$ of a separation line into the stable manifold $\Ws$ of a reattachment line, a material surface repelled from the wall into one drawn towards it, and changes the sign of the rate; we use them in this form, and the theory of separation is meant here to include both events. The reversal holds for the kinematics of a given velocity field, not for the dynamics that produces it, so whether separation and reattachment behave alike in a turbulent flow is left open: only reattachment is measured here. For the rate of \citet{sadr2024turbulent}, we are not aware of an earlier application to it.

A scale-resolved field of the thermal celerity may supply part of what lies between the wall and the flow above. Over a separated flow the conversion from celerity to height fails, because the mean profile changes sign across the layers that the scales see, but the zero of the mean celerity needs no coefficient: it can be matched to the reversal of the mean flow averaged over a layer next to the wall. If the celerity of each band follows the velocity of such a layer, of a definite effective depth, then each criterion, applied to the celerity, speaks of that layer, and so of that scale.

Our aim is to determine which ingredients of a multiscale description of separation and reattachment can be extracted from a wall image, and what each of them needs from the flow to be effective. The flow is a turbulent boundary layer in water, on a wall heated at constant flux, that separates at the edge of a backward-facing ramp and reattaches downstream. Its thermal footprint is tracked scale by scale on time-resolved TSP images, on both the attached wall upstream of the ramp and over the recirculation and the recovery downstream. The celerity alone does not give a height: it needs a supporting measurement, simultaneous or not. Here two are available. The skin friction of a RANS solution of the same geometry \citep{costantini2023} gives the friction velocity on the attached wall, and a Lagrangian particle tracking (LPT), taken in a separate run, gives the mean velocity on both sides of the ramp. On the attached wall the two together turn the celerity into a height; over the recirculation the LPT alone turns the zeros into depths. A wall image coupled with such ancillary information, even a single mean profile, can thus be read in depth (\S\ref{sec:after}): each scale is associated with a distance from the wall, and the bands of a single image stack into a quasi-three-dimensional representation of the flow next to the wall, one layer per scale.

Section~\ref{sec:criteria} applies each criterion to the celerity of each scale, one per subsection. In the sense of \citet{prandtl1904}, each scale places reattachment at its own position, where its mean celerity vanishes. In the sense of \citet{lighthill1963} and \citet{surana2006}, the critical points of the celerity and the manifolds that join them draw the reattachment line of each scale at a single instant. In the sense of \citet{sadr2024turbulent}, the divergence of the celerity gives, in the mean, the rate at which the layer is pushed away from the wall or drawn towards it, and shows where the fluid comes down. Accumulated over a finite time, after \citet{haller2004exact}, this rate places a line on the zero of each scale, and says how strong the attraction is there. \citet{sadr2024turbulent} detect separation from the instantaneous rate. On this dataset, at a single instant, the celerity gives only its sign, at the critical points: it tells where the fluid is drawn towards the wall or pushed away from it, not how fast.

The celerity of temperature fluctuations on TSP has been used before to read the flow behavior at the wall. It was proposed to capture the wall topology in the presence of a laminar separation bubble on a NACA 0015 profile \citep{miozzi2019}. There and in \citet{miozzi2020} the propagation of the temperature pattern was turned into $\utau$ through a fixed constant of order ten \citep{kim1993} and a Prandtl-number factor related to the fluid and the thermal boundary conditions \citep{hetsroni2004}. \citet{costantini2021} identified critical lines on a profile at transonic flow conditions, while \citet{miozzi2024} reported qualitative and quantitative tests of that chain against an LPT measurement around a wall-mounted cube, processed with Shake-the-Box \citep[STB,][]{schanz2016}. \citet{liu2024} grounded it in the transport of the boundary enstrophy, and, more recently, \citet{costantini2026ramp} applied it to the ramp studied here. Those estimators are Eulerian, one value per point and time, without scale. Here the footprint is tracked with YATTS \citep{miozzi2026part3,miozzi2026part1}, which delivers the celerity as a Lagrangian sparse field in $x$, $z$ and $t$ at each wavelength (\S\ref{sec:tspdata}).

Reattaching flows have been reviewed by \citet{eaton1981}. The bubble they enclose moves at low frequency \citep{kiya1983,driver1987,taifour2016}, and its reattachment has been resolved in direct simulations of the backward-facing step \citep{le1997} and of a pressure-induced separation \citep{na1998}. 

The TSP dataset available from the ramp campaign covers the wall upstream and downstream of the ramp (figure~\ref{fig:gwb_adamant_plate}), and misses only the ramp itself, where the flow separates: it includes the attached wall before, and the recirculation, the reattachment and the recovery after. The footprint is thermal, at a Prandtl number of about seven; how the temperature of the wall records the stress is discussed in \S\ref{sec:thermal}.

\subsection{The thermal footprint of the stress}\label{sec:thermal}

The stress is the action of the near-wall structures on the wall. On a wall heated at constant flux, the temperature records how efficiently the same structures remove heat from it, thus revealing the pattern of the stress. Temperature is a passive scalar, carried by the same velocity field, and the pattern of its fluctuations resembles that of the velocity fluctuations. How closely depends on the Prandtl number, on the wall condition and on the pressure gradient: near the wall their two-point coherence follows the position in the momentum layer more than in the thermal one \citep{xia2023thesis}; at $\Pran = 0.71$, on an isothermal wall and at zero pressure gradient, the two sets of streaks nearly coincide, while under constant heat flux the thermal streaks are wider \citep{kong2000direct}.

The celerity of the temperature fluctuations follows that of the velocity fluctuations, lower by a factor that depends on the Prandtl number and on the wall condition. Close to the wall, $y^+ < 2$, \citet{hetsroni2004} find it lower by $\Pran^{-1/3}$ on an isothermal wall and by $\Pran^{-1/2}$ under constant heat flux; under constant flux it is already lower at $\Pran = 1$. Farther from the wall the two celerities converge: there the wall condition loses its influence, and both patterns are advected by the surrounding fluid at nearly the local mean velocity \citep{kim1993,delalamo2009}. The values of \citet{hetsroni2004} come from space-time correlations, which give one celerity for all the scales together, on a thermal field fully developed along the wall. Here the factor is applied scale by scale, on a thermal layer still developing; the coefficient it returns is compared with that of the turbulent channel in \S\ref{sec:before}.

The heating starts $212$~mm upstream of the ramp shoulder, well downstream of the origin of the momentum layer, so the thermal layer is thinner than the momentum layer and still grows inside it along the field of view \citep{xia2026unheated}. The velocity field is unchanged, but the temperature no longer follows it at every scale \citep{xia2023thesis}: the small scales keep their coherence with the velocity near the wall, while the structures that reach beyond the edge of the thermal layer lose it. The footprint is rewritten at every position, by the thermal layer found there. The coefficient measured here is therefore local (\S\ref{sec:before}), and the coarsest scales would be the first to depart from the factor.

The paper is organized as follows. \S\ref{sec:tspdata} presents the experiment and the processing chain, and \S\ref{sec:before} analyses the attached wall, where the sensor is calibrated. \S\ref{sec:criteria} takes the four criteria in turn, one per subsection, with the particle tracking to give the depths and the wall pressure as a check. \S\ref{sec:discussion} gives the range of scales that the flow allows, and what a measurement would need to reach the finest of them; \S\ref{sec:conclusions} concludes. The symbols are collected in appendix~\ref{app:nomenclature}.

\section{Experiment and processing chain}\label{sec:tspdata}

\begin{figure}
	\centering
	\includegraphics[width=1\linewidth,trim=0cm .0cm .5cm -.5cm, clip]{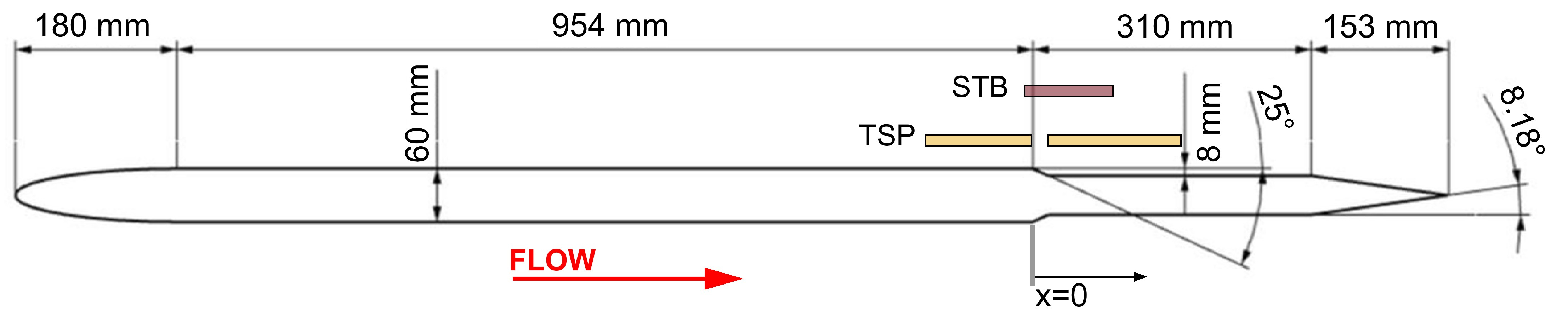}
	\caption{The plate with the backward-facing ramp (not to scale), shoulder at $x = 0$. The TSP fields of view (yellow) lie upstream and downstream of the ramp; the LPT volume (brown) spans the ramp, where the flow separates.}
	\label{fig:gwb_adamant_plate}
\end{figure}

The experiment is that of \citet{costantini2026ramp}, in the Large Water
Tunnel of TU Braunschweig. Figure~\ref{fig:gwb_adamant_plate} shows the
plate, and table~\ref{tab:conditions} collects the conditions used here.

\begin{figure}
	\centering
	\includegraphics[width=\textwidth]{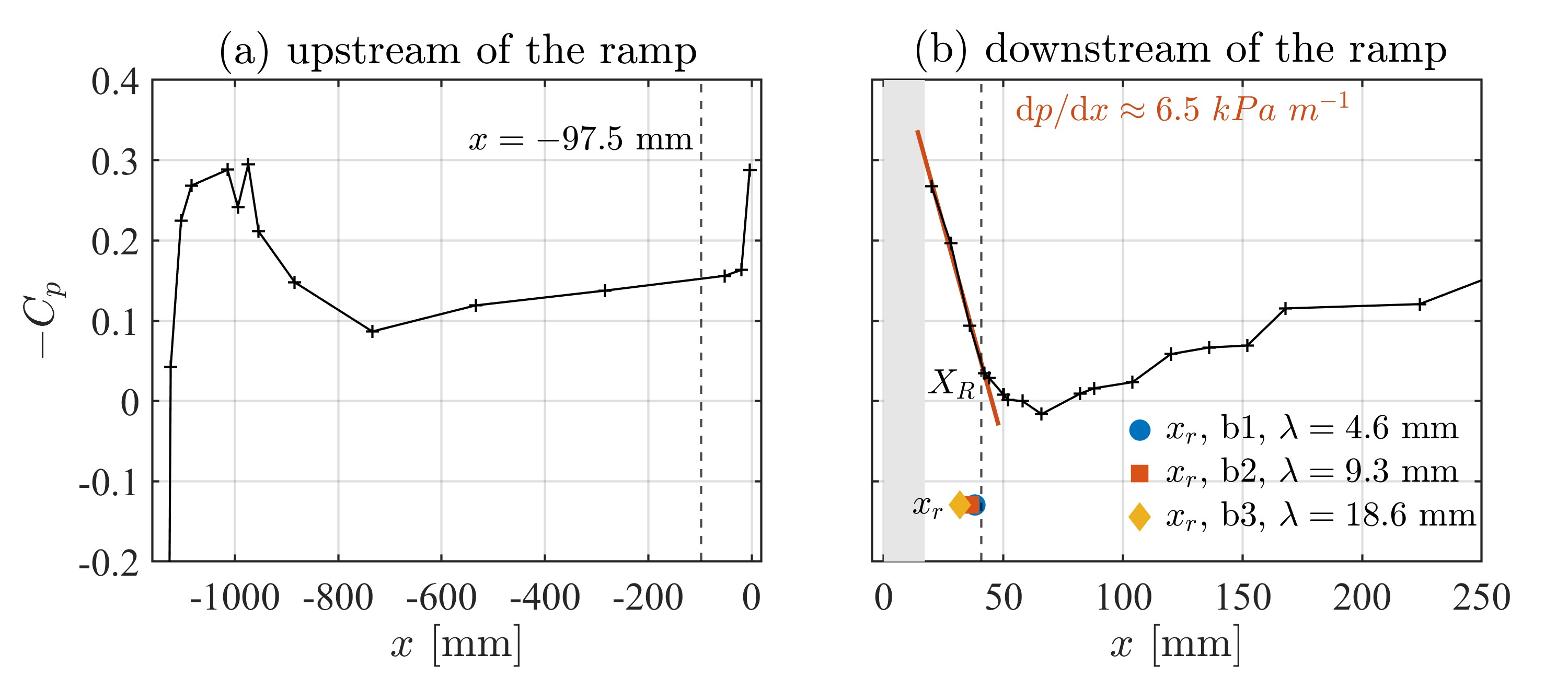}
	\caption{The wall pressure along the centreline, from the taps of the same
		campaign in water at the same $\Rey_{h_r}$ (table~\ref{tab:conditions}),
		as the pressure coefficient $C_p$ referred to $q = \rho U_\infty^2/2$, with
		$\rho$ the density of water and $U_\infty = 1.1$~m\,s$^{-1}$; the pressure
		gradient is $\mathrm{d}p/\mathrm{d}x = q\,\mathrm{d}C_p/\mathrm{d}x$.
		(a) From the leading edge to the shoulder: the development along the plate,
		a nearly flat $-C_p$ at the zero-gradient station $x = -97.5$~mm (dashed) and
		the acceleration over the last $20$~mm; the stagnation tap at the leading
		edge, $C_p \approx 1$, is off scale. (b) Downstream, to $x = 250$~mm: the
		ramp (grey), the recovery over the reversed flow and its mean gradient over
		$20$--$42$~mm (line), the mean reattachment $X_R$ of the
		particle tracking (dashed) and the reattachment positions $x_r$ of the three
		bands (markers, legend).
	}
	\label{fig:cp}
\end{figure}

The coordinate $x$ is streamwise, measured from the shoulder of the ramp,
$y$ is wall-normal and $z$ spanwise. Transition is forced far upstream,
and the boundary layer reaches the shoulder in a  turbulent state, about two and a
half ramp heights thick. The pressure gradient is mildly favourable along
the plate and strongly favourable over the last two ramp heights before
the shoulder; downstream it is adverse over the reversed flow and
favourable again farther on (figure~\ref{fig:cp}). 
The wall is heated at
constant flux from beneath the paint, and the camera sees a surface
temperature modulated by how efficiently the flow removes heat. The plate is vertical, so buoyancy acts along the span; \citet{costantini2026ramp} estimate the Richardson number in the recirculation at about $10^{-3}$, two orders below the threshold of $0.1$ above which buoyancy becomes relevant. The temperature is therefore a passive scalar. 

The mean spanwise thermal celerity over the recirculation is below one millimetre per second: $0.56 \pm 0.14$ and $0.53 \pm 0.23$~mm\,s$^{-1}$ upward on the two finer bands and $0.0 \pm 0.5$~mm\,s$^{-1}$ on the coarsest (eight time blocks), against a scatter of single values of $19$ to $25$~mm\,s$^{-1}$, the turbulent fluctuation included. It is under one per cent of the reversed flow.

The LPT, taken with the wall unheated in a run matched in Reynolds number, places reattachment where the zeros of the heated run converge, within $0.15$ to $0.35$~mm, comparable to the accuracy with which the two runs are aligned (\S\ref{sec:after}). The heating should leave the flow practically unchanged: buoyancy is negligible at this Richardson number, and the mean wall temperature rises only by $0.2$ to $0.4$~K above the water, which lowers the viscosity at the wall by one per cent at most. Two datasets containing pressure $\overline{p}(x)$, velocity $\overline{\bm{U}}(x,y)$, and TSP $T(x,0,z,t)$ data were analysed, one collected upstream of the ramp and the other downstream.

\begin{table}
\centering
\begin{tabular}{ll}
\toprule
Ramp              & $25^\circ$, height $h_r = 8$~mm; shoulder at $x = 0$, \\
                  & $x_h = 1.134$~m downstream of the leading edge \\
Boundary layer    & Tripped $1.004$~m (about $50\,\delta_{99}$) upstream of the shoulder; \\
                  & $\delta_{99} \approx 20$~mm $= 2.5h_r$ at the shoulder \\
Heating           & Constant flux $3$~kW\,m$^{-2}$ from $x = -212$~mm, \\
                  & carbon-fibre layer beneath the paint \\
Plate             & Vertical, $z$ upward; Richardson number $\approx 10^{-3}$ in the recirculation \\
Paint             & Europium in polyurethane, $40\,\mu$m, on a $200\,\mu$m screen layer \\
Imaging           & $2048\times1952$ at $f_s = 1$~kHz, $0.145$~mm\,px$^{-1}$, $300\times285$~mm$^2$ \\
Temperature resolution & below $1$~mK, against fluctuations of some $10$~mK \\
Datasets           & Upstream, $x = -119.8$ to $-0.3$~mm; downstream, $19.2$ to $174.7$~mm \\
                  & $12.5$~s each, analysed on a $0.58$~mm grid \\
TSP run		      & $U_\infty = 1.1$~m\,s$^{-1}$, water at $19^\circ$C, tunnel at $0.16$~MPa \\
                  & $\Rey_{x_h} = 1.2\times10^{6}$, $\Rey_{h_r} = 8800$, $\Pran = 7.2$ \\
LPT run (Shake-the-Box) & $U_\infty = 1.0$~m\,s$^{-1}$, same $\Rey_{h_r}$, separate entry at $0.10$~MPa \\
                  & volume $85\times90\times15$~mm$^3$, $20\,\mu$m polyamide particles \\
Wall pressure     & $40$ centreline taps, $x = -1134$ to $440$~mm, same $\Rey_{h_r}$ \\
\bottomrule
\end{tabular}
\caption{The ramp experiment of \citet{costantini2026ramp}, restricted to
what this work uses. The $0.58$~mm grid is the camera grid reduced by a factor of
four, in two levels of an image pyramid.}
\label{tab:conditions}
\end{table}

No wall stress measurement is done in parallel to the TSP. For the same geometry in air, a
RANS solution of the companion campaign \citep{costantini2023} provides the
skin-friction coefficient $\cf$, here used only on the attached wall upstream of
the ramp. It holds a plateau of $3.5\times10^{-3}$, the
zero-pressure-gradient value, until about $150$~mm before the shoulder, then rises
with the favourable gradient, slowly at first, to $3.6\times10^{-3}$ at $x = -97.5$~mm, and to $5$--$6\times10^{-3}$ at the shoulder. 

The RANS was computed for the air campaign, at $\Rey_x = 1.6\times10^6$ against $1.2\times10^6$ in water. At the same position $x/h_r$ we take its $\cf$ and scale it to the water run with the turbulent flat-plate law $\cf \propto \Rey_x^{-1/5}$: $\cf$ rises by $6\%$, and $\utau$ by $3\%$.

In this experimental campaign, a set of LPT flow measurements was done at the same $\Rey_{h_r}$ of the TSP ones by STB: at $1.0$~m\,s$^{-1}$ instead of $1.1$~m\,s$^{-1}$, with the water temperature set to keep the Reynolds number. The velocity statistics are those of \citet{costantini2026ramp}, averaged over time and span, on a grid of $0.02$~mm across the wall layer and $0.2$ to $0.4$~mm along the wall. Below $0.2$~mm from the wall the LPT bins are not used: there the mean velocity is taken linear to zero at the wall. Reattachment is the zero of $u$ at that height, $X_R = 40.8 \pm 0.2$~mm. 

The footprint is tracked with YATTS \citep{miozzi2026part3,miozzi2026part1}, the multiscale successor of the feature tracker YATS \citep{miozzi2004particle,stanislas2008}: it follows each feature of the footprint on a hierarchy of scales and delivers the celerity as a field in $x$, $z$ and $t$ at each wavelength $\lambda$. It has two formulations: i) the \emph{intensity tracker} imposes the constancy of the band-passed thermal image, ii) the \emph{phase tracker} that of the phase of the thermal image passed through a bank of quadrature filters. Each band is labelled by the wavelength $\lambda$ of its filter. Both formulations return the same quantity, the celerity at which the pattern of that band travels along the wall.

Three bands of the temperature maps, called b1 to b3 below, of wavelength $4.6$, $9.3$ and $18.6$~mm (or $214$, $433$ and $866\,\ell_\nu$), are investigated and reported here (table~\ref{tab:c_ref}). Two intermediate bands, of $6.6$ and $13.1$~mm ($307$ and $609\,\ell_\nu$), add points to the effective depth as a function of the wavelength (\S\ref{sec:after}) and, with a band of $26.2$~mm ($1219\,\ell_\nu$), to the heights on the attached wall (\S\ref{sec:before}); every other result uses the three bands. A coarser band, $\lambda = 37$~mm, is tested and excluded because its zero falls within the edge margin of the field of view; for the same reason the $26.2$~mm band is not used over the recirculation. 

The images pass through a noise-removal chain, with a spatial and a
temporal filter. The spatial filter aims to remove the uncorrelated, white noise in the
background. It modifies the classical Gaussian smoothing technique by squeezing the Gaussian bell
according to the local temperature gradients \citep{miozzi2019,miozzi2020}. The temporal filter \citep{hosseini2017finite} removes the noise from the time history of each pixel but correlates the noise of frames up to the temporal extension of the filter itself (four apart, in this work) \citep{miozzi2026part3}. The interval between the two frames of a pair is therefore at least five frames; it is also bounded from above, since the displacement of a pattern between the two frames must stay below a quarter of its wavelength (\S\ref{sec:discussion}). At $6$~ms the second condition holds on the finest band up to about $190$~mm\,s$^{-1}$, above the celerities of the bubble and at the limit of those of the attached wall; this interval is used throughout, on the whole record, $12.5$~s.

Between two frames $6$~ms apart, a single feature moves by little more than its own uncertainty: on the attached wall the scatter of its displacement is about as large as the displacement on the finest band, and about half as large on the coarsest, with either tracker. Each band's celerity is therefore smoothed along the track of its feature by a running median, the track median filter, which halves this scatter. It uses the median of five consecutive samples of the same track, $6$~ms apart and centred on the sample; together they span $30$ frames, $\pm15$~ms. It changes the coefficient on the attached wall by less than one per cent \citep{miozzi2026part3} and the reattachment positions by less than $0.05$~mm.

\begin{figure}
	\centering
	\includegraphics[width=0.8\linewidth]{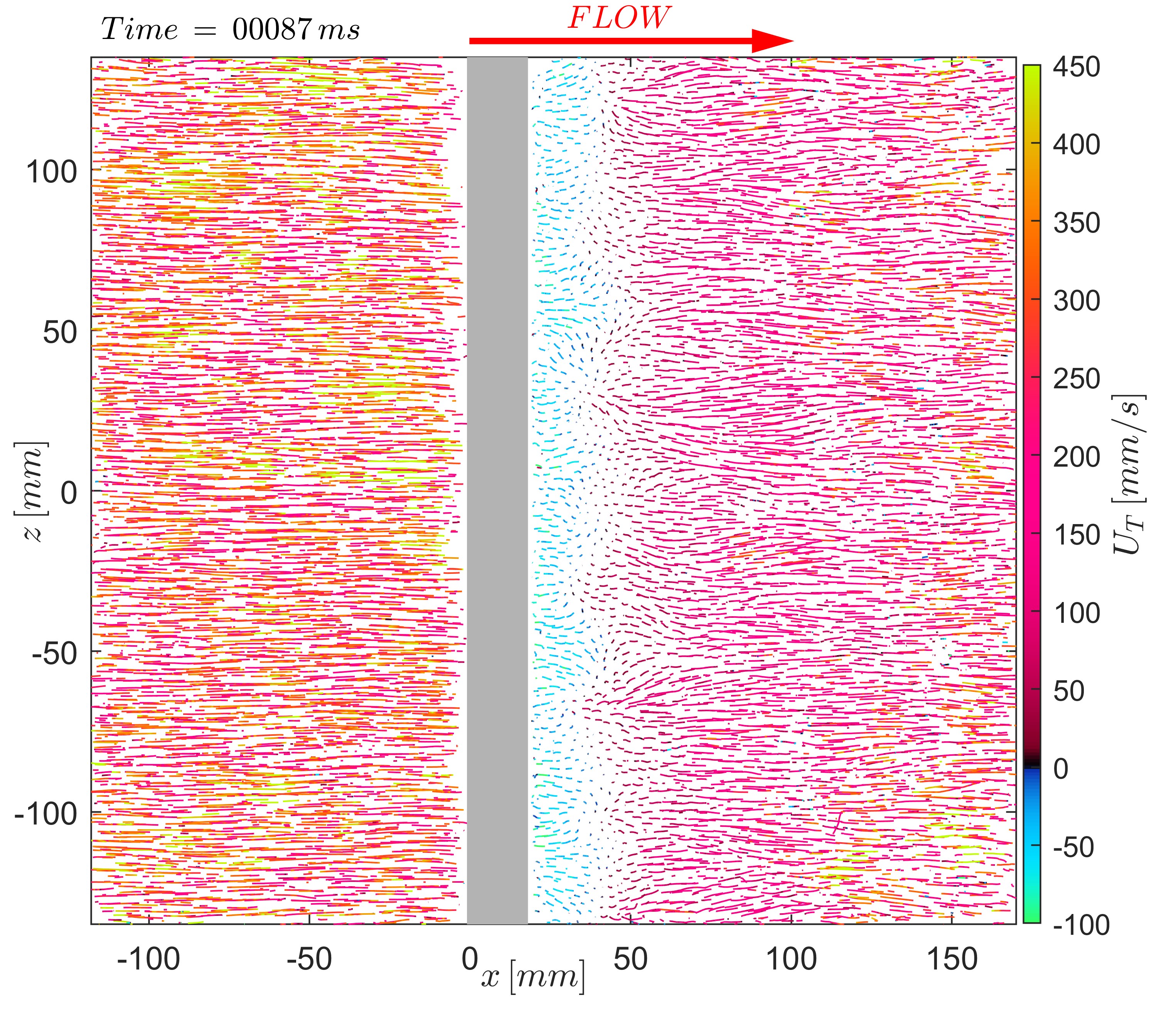}
	\caption{A snapshot of the tracking results on the broadband, the image before the band-pass filters, with trajectories extended over 15 time instants. The flow is from the left. Trajectories are colored by the signed streamwise celerity component, $U_T$. Upstream of the ramp (the gray vertical strip), the flow remains attached; the pressure gradient is nearly zero far from the shoulder, and the flow accelerates over the last $20$~mm. Downstream, negative velocities associated with the reverse flow delineate the extent of the recirculation bubble. Reattachment occurs at $x \approx 40$~mm, beyond which the flow resumes its downstream motion. The cusp-like arrangement of the trajectories reveals the piecewise nature of the reattachment manifold $\Ws$, which is not aligned along a straight spanwise line. See \citet{movie1_2026} for the full movie.}
	\label{fig:cometfull00028}
\end{figure}

Figure~\ref{fig:cometfull00028} shows the tracked features at one instant, with their tracks reported over 15 frames.

Near an edge a band is computed partly from the padding of its band-pass and its celerity is biased towards zero;
the margins where the bias exceeds twice its scatter, from $2$ to $13$~mm, were measured and the points within them are discarded.

\subsection{The celerity as a probe of the turbulent wall layer}\label{sec:companion}
The celerity of a wall footprint becomes a probe of the wall layer once it is calibrated on a flow of known answer. In a direct numerical simulation (DNS) of a turbulent channel the stress pattern was tracked scale by scale \citep{miozzi2026part1}, on the streamwise velocity fluctuation at $y^+ = 0.22$, where the mean profile is linear and the velocity is proportional to the wall stress \citep{miozzi2026part3}: next to the wall the two share their pattern, and with it their celerity. Two results make the celerity of the stress pattern, $\UU$, a probe. The first is the coefficient $\CU$ of the sensor relation \eqref{eq:closure}: its median is the classical $\CU \approx 10$, nearly flat over the resolved scales, effective wavelengths from $56$ to $705\,\ell_\nu$: across a factor five in wavelength it rises by three to four per cent, as \citet{renard2015} find for the near-wall convection velocity, and at larger scales it grows faster, as skin-friction events at those scales convect toward the mean velocity of the logarithmic region \citep{hutchins2011three}.
The second is that the mean $\UU$, read on the mean velocity profile of the same channel, gives a definite distance from the wall, the \emph{advection height}, $y^+ = 13$--$15$ on every scale, in the near-wall cycle.

Table~\ref{tab:companion} collects these and the other results on which the probe relies, with their uncertainties. Those of \citet{miozzi2026part1} fix the calibration on the attached wall (\S\ref{sec:before}); those of \citet{miozzi2026part3} fix the processing. On a heated wall with attached flow the probe is read in progressive steps (\S\ref{sec:before}): the thermal celerity $\UT$ is measured; the factor of \citet{hetsroni2004} converts it into the celerity of the stress pattern, $\UU = \Pran^{1/2}\,\UT$; and $\CU = \UU/\utau$ is read on the mean profile measured by the LPT.
\begin{table}
\centering
\footnotesize
\begin{tabular}{lll}
\toprule
result & value & source \\
\midrule
\parbox[t]{4.3cm}{\raggedright $\CU$ of the stress pattern, turbulent channel, $\Ret = 1000$} & \parbox[t]{9.2cm}{\raggedright median $9.99$--$10.68$ over $\lambda^+ = 56$--$705$ (intensity tracker); within $0.6$ per cent of $10.3$ on $\lambda^+ = 97$--$341$; phase tracker within one per cent; spread between blocks below half a per cent} & \citet{miozzi2026part1} \\[2pt]
\parbox[t]{4.3cm}{\raggedright advection height} & \parbox[t]{9.2cm}{\raggedright $y^+ = 13$--$15$ on every band; half of the features within $y^+ = 11$--$17$} & \citet{miozzi2026part1} \\[2pt]
\parbox[t]{4.3cm}{\raggedright trackers on fields of known answer} & \parbox[t]{9.2cm}{\raggedright a uniform shift is returned within $0.005$ per cent; the two trackers agree within one per cent} & \citet{miozzi2026part3} \\[2pt]
\parbox[t]{4.3cm}{\raggedright noise correlated by the temporal filter} & \parbox[t]{9.2cm}{\raggedright correlation $0.69$, $0.15$, $-0.08$, $-0.04$ at one to four frames, below $0.003$ from five frames on: pairs six frames apart; the clean $\CU$ at the scales of the ramp bands changes by at most three per cent up to $\delta t^+ \approx 15$} & \citet{miozzi2026part3} \\[2pt]
\parbox[t]{4.3cm}{\raggedright track median filter, five samples, $\pm15$~ms} & \parbox[t]{9.2cm}{\raggedright median of $\CT$ unchanged within one per cent; the spread halves} & \citet{miozzi2026part3} \\[2pt]
\parbox[t]{4.3cm}{\raggedright response of the coating, thermal celerity} & \parbox[t]{9.2cm}{\raggedright below five per cent at $145$~mm\,s$^{-1}$; up to thirteen per cent at $29$~mm\,s$^{-1}$ for a pattern living $70$~ms (coupled model)} & \citet{miozzi2026part3} \\[2pt]
\bottomrule
\end{tabular}
\caption{The results on which the probe relies, with their uncertainties and sources.}
\label{tab:companion}
\end{table}

\section{The attached wall: from the thermal footprint to the advection height}\label{sec:before}

Upstream of the ramp the flow is attached and its stress is known from a RANS of the same geometry in air, carried to the Reynolds number of the water run, so the celerity can be checked against it: in magnitude, through its coefficient, and in shape, as the stress changes along the mean pressure gradient.

The coefficient of the thermal footprint is $\CT = \UT/\utau$, with $\UT$ the celerity of the footprint of a band. It is evaluated at $x = -97.5$~mm, where the wall pressure shows a layer close to zero pressure gradient, the \emph{zero-gradient station} (figure~\ref{fig:cp}a). There the reference stress, adapted from the air to the water run, has $\cf = 3.80\times10^{-3}$, which gives $\utau = U_\infty\sqrt{\cf/2} = 47.9$~mm\,s$^{-1}$, uncertain by about $1.5$ per cent, and $\ell_\nu = 21.5\,\mu$m; further downstream $\utau(x)$ follows the local $\cf$. The LPT does not reach this station; where it overlaps the RANS, over the last $15$~mm before the shoulder, their $\cf$ agree within two per cent.

\begin{figure}
\centering
\includegraphics[width=\textwidth]{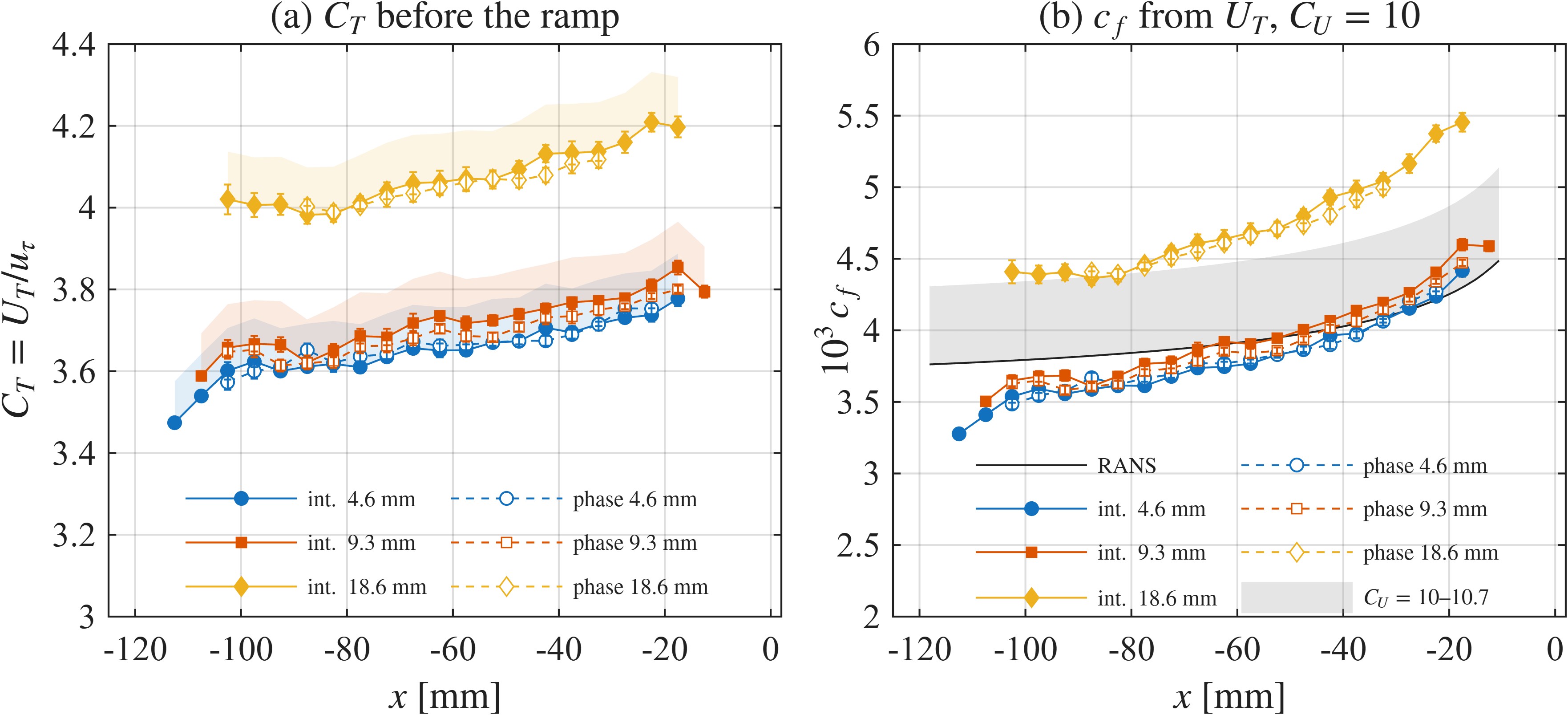}

\caption{The upstream dataset, over the attached flow, against the reference stress of the RANS \citep{costantini2023}, at $6$~ms,
track median filter over $\pm15$~ms: intensity tracker (filled) and phase tracker (open); $5$~mm bins; bins
reaching into the measured edge margins are discarded, for the phase tracker widened by $1.2$ window radii; bars,
one standard deviation of a block bootstrap over eight contiguous time blocks. (a) The coefficient
$\CT = \UT/\utau$, with $\utau(x)$ from the local $\cf$ of the RANS carried to the water run; shaded, the change of
level if the Reynolds correction of $\cf$ is left out. (b) The skin-friction coefficient from the thermal celerity,
$\cf = 2(\UT\,\Pran^{1/2}/\CU U_\infty)^2$ with $\CU = 10$ and $\Pran = 7.2$ \citep{hetsroni2004}, against the
RANS (line); shaded, where the points would fall for $\CU = 10$--$10.7$. On every band $\cf$ from the thermal celerity rises
about twice as fast as that of the RANS.
}
\label{fig:zpg_cf}
\end{figure}

In magnitude the thermal footprint is much slower than the stress pattern: $\CT = 3.6$--$4.0$ on the three bands, with either tracker (table~\ref{tab:c_ref}).

This slowness is predicted by \citet{hetsroni2004} for a constant heat flux at the wall, the heating condition of this experiment (\S\ref{sec:thermal}). With $\CU \approx 10$ for the stress pattern (\S\ref{sec:intro}) and $\Pran = 7.2$, the factor gives $\CT = 3.7$. Applied the other way, the same factor gives the celerity of the stress pattern, $\UU = \Pran^{1/2}\,\UT = \CU\,\utau$, and its coefficient, $\CU = \CT\,\Pran^{1/2} = 9.7$--$10.8$: the value of the turbulent channel. With $\CU = 10$, the celerity gives $\cf$ within seven per cent of the RANS on the two finer bands, and fifteen per cent above it on b3 (figure~\ref{fig:zpg_cf}b).

The factor assumes an ideal wall at constant flux, while here the heater lies under a layer of paint, $240\,\mu$m thick. At the frequencies of the bands the temperature fluctuations penetrate the paint by $30$ to $55\,\mu$m, a quarter of its thickness at most, and do not reach the heater, so the water exchanges heat with the paint alone. How strongly a wall damps the temperature fluctuations at its surface is measured by its effusivity, zero for an ideal constant-flux wall and infinite for an isothermal one; that of the paint is about $0.4$ of the water's. In a linear model of the near-wall temperature response (appendix~\ref{app:memory}), the thermal celerity on such a wall stays within three per cent of the constant-flux one, five at most, and depends on the Prandtl number in the same way: the constant-flux factor holds.

The slowness of the thermal footprint therefore comes from the fluid and from the wall condition, not from the sensor. The coating changes the thermal celerity by less than five per cent on the attached wall \citep{miozzi2026part3}. In air, at $\Pran = 0.71$, where heat and momentum are nearly similar next to the wall \citep{kong2000direct}, the small features of the thermal footprint on a heated foil travel at about $10\,\utau$ \citep{foroozan2025instantaneous}, as the stress pattern does. The streaks agree with the wall condition as well: they are at least as wide as expected for thermal streaks under constant heat flux at a Prandtl number above one \citep{kong2000direct,foroozan2025instantaneous,balasubramanian2023direct,kim2023interpretable}.

\begin{table}
{\footnotesize\setlength{\tabcolsep}{4pt}
\begin{center}
\begin{tabular}{lcccc}
\hline
band & $\lambda^+$ & $\UT$ [mm\,s$^{-1}$] & $\CT$, intensity, $6$~ms & $\CT$, phase, $6$~ms \\
\hline
b1, $4.6$~mm  & 214 & 174 & 3.6 & 3.6 \\
b2, $9.3$~mm  & 433 & 176 & 3.7 & 3.7 \\
b3, $18.6$~mm & 866 & 192 & 4.0 & 4.0 \\
upstream dataset, $\CT\,\Pran^{1/2}$ & 214--866 & & 9.7--10.8 & 9.7--10.8 \\
turbulent channel DNS, stress pattern, any band & 56--705 & & 10.0--10.7 & 9.9--10.6 \\
\hline
\end{tabular}
\end{center}}
\caption{The coefficient $\CT$ of the thermal footprint on the upstream dataset,
at the zero-gradient station $x = -97.5$~mm, against the stress pattern of
the turbulent channel DNS of \citet{miozzi2026part1}. $\UT$ is the celerity on the intensity tracker at
$6$~ms; $\CT = \UT/\utau$, with $\utau$ from the local $\cf$ of the RANS, on the intensity tracker and on the phase tracker, both at $6$~ms. Each band's celerity is a
track median filter over $\pm15$~ms. The fourth row is the coefficient of the stress pattern inferred from $\CT$ through the constant-flux factor $\Pran^{1/2}$ of \citet{hetsroni2004}, with $\Pran = 7.2$. For the turbulent channel the $\lambda^+$ column gives the range of its effective wavelengths, and the last two the intensity and the phase tracker at its single frame interval.}
\label{tab:c_ref}

\end{table}

\begin{figure}
	\centering
	\includegraphics[width=\textwidth]{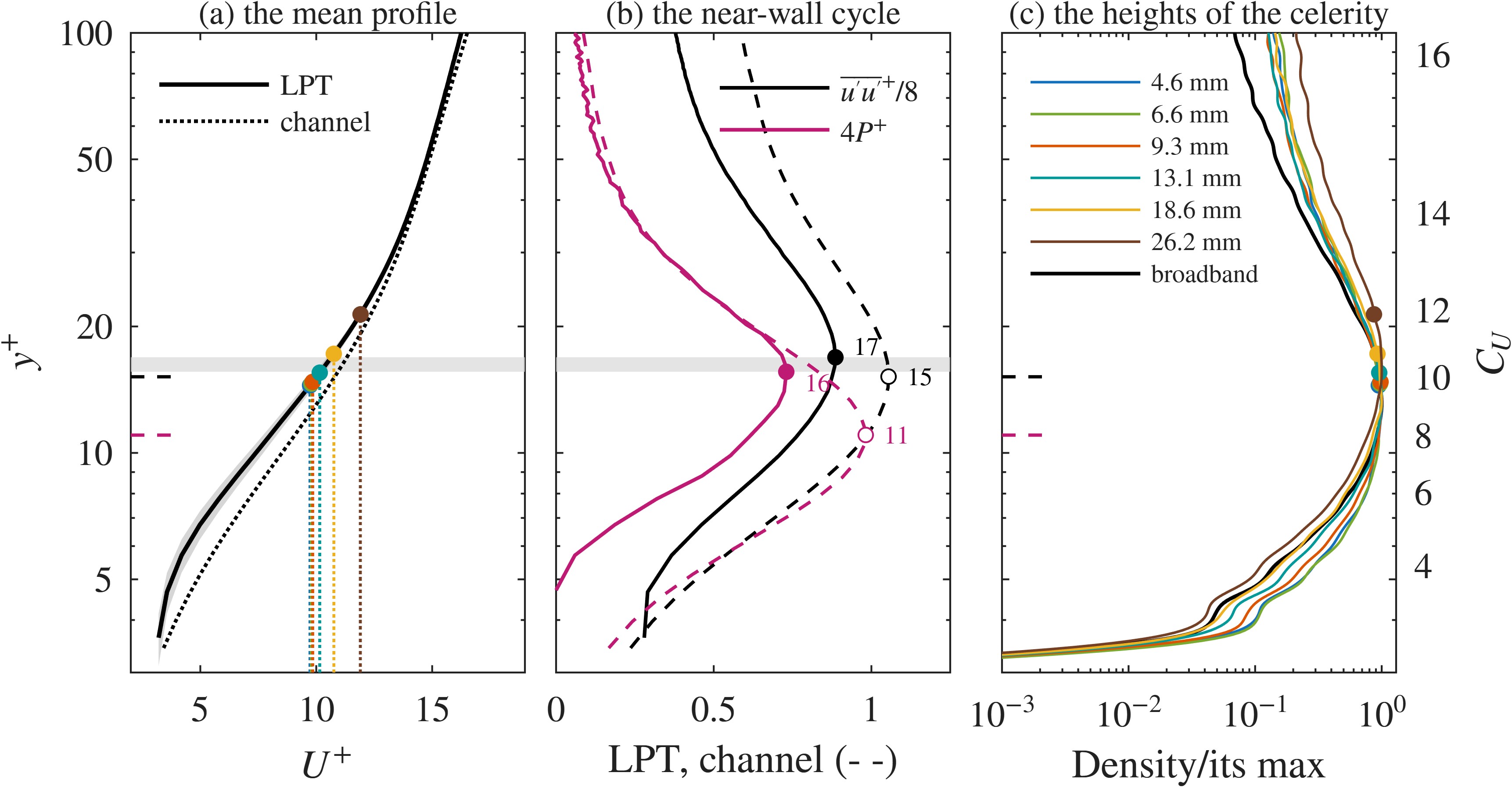}

	\caption{The heights of the stress-pattern celerity on the attached wall, in parallel with the turbulent channel
		\citep[][figure~3]{miozzi2026part1}. (a) The mean velocity profile of the LPT, $-15 \le x \le -1$~mm,
		in wall units, used as a look-up table; dotted black, the profile of the turbulent channel. The LPT does
		not resolve the wall: $\utau$ and the position of the wall come from a fit of the log law, uncertain
		by about $10\,\mu$m, which moves every height by half a viscous length. Each band enters at the median of $\CU = \CT\,\Pran^{1/2}$ at $x = -97.5$~mm
		(dotted, coloured) and is read at the height where the profile reaches it (dots, coloured as in c); the bands
		of $\lambda^+ = 214$, $307$ and $433$ nearly coincide. (b) The near-wall cycle: $\overline{u'u'}^+/8$ and
		$4P^+$, with $P^+ = -\overline{u'v'}^+\,\mathrm{d}U^+/\mathrm{d}y^+$, from the LPT on the same bins
		(solid) and from the turbulent channel (dashed); dots, their peaks, with their $y^+$. (c) The
		thermal celerity of every feature of the intensity tracker at $6$~ms, track median filter over $\pm15$~ms,
		turned into a height in the same way, $U^+(y^+) = \CU$, with $\Pran^{1/2}$ applied to each feature:
		density in $\log y^+$, smoothed over $0.02$ decade and divided by its maximum, one curve per band,
		from $\lambda^+ = 214$ to $1219$, and the broadband; dots, the median heights; right axis, the value
		of $\CU$ at each height. Between $3$ and $12$ per cent of the features of each band are slower than
		the first point of the profile and have no height. Shaded in every panel, the span between the peaks of the production and of $\overline{u'u'}$ in the LPT, $y^+ = 15.6$--$16.9$; dashed ticks in (a) and (c), the same
		peaks in the turbulent channel.}
	\label{fig:lut}
\end{figure}

Read on the mean velocity profile, $\CU$ gives the height at which the stress pattern travels, its advection height. $\CT$ cannot be read in this way: it is the speed of the thermal record, not of the action that leaves it. On the attached wall the LPT measures the profile next to the shoulder (figure~\ref{fig:lut}a). Through this profile, $\CU$ at the zero-gradient station places the stress pattern of the finer bands, $\lambda^+ = 214$--$433$, at $y^+ = 14.5$--$14.8$, in the near-wall cycle: the advection height of the turbulent channel, $y^+ = 13$--$15$. The profile is measured $80$~mm downstream, where the accelerated layer is slower near the wall; at the zero-gradient station the same celerity would lie slightly closer to it. The coarser bands travel higher, up to $y^+ = 21.4$ for $\lambda^+ = 1219$. The heights are uncertain by about $\pm0.6$ viscous lengths, but the uncertainty moves the bands together and leaves their order.
The band of $26.2$~mm, longer than the boundary layer is thick, lies above the near-wall cycle: its footprint is carried by attached eddies centred further from the wall \citep{townsend1976,delalamo2009}, the smallest of the large-scale motions, still far from the very-large-scale ones \citep{hutchins2007evidence}. On the other bands single features spread around these heights, over $y^+ \approx 10$--$30$ (interquartile range; figure~\ref{fig:lut}c).

Towards the shoulder the celerity rises with the stress, and the finer scales stay in the near-wall cycle. From the zero-gradient station to $x = -22.5$~mm the thermal celerity rises by $8$ to $11$ per cent on every band, where $\utau$ rises by five (figure~\ref{fig:zpg_cf}). The profile is measured further on, in the strong acceleration before the shoulder (figure~\ref{fig:cp}a). There the acceleration parameter $K = (\nu/U_e^2)\,\mathrm{d}U_e/\mathrm{d}x$, with $U_e = U_\infty(1-C_p)^{1/2}$ the velocity at the edge of the layer, is $2.5\times10^{-6}$, and the pressure gradient in wall units, $\Delta_p = (\nu/\rho\utau^3)\,\mathrm{d}p/\mathrm{d}x$, is $-0.03$: both are nearly a hundred times their values at the zero-gradient station. The LPT shows the near-wall cycle weaker and, in wall units, further from the wall than in the turbulent channel (figure~\ref{fig:lut}b), and the mean velocity near the wall lower (figure~\ref{fig:lut}a). At $x = -17.5$~mm, where the thermal celerity is measured next to the LPT profile, with $\utau$ from the LPT, $\CU$ is still that of the channel, tracked at the same wavelengths and over a comparable interval in wall units, within $2.2$ per cent: in units of $\utau$ the stress pattern travels as fast as in the channel. On this slower profile the same velocity is found further out, at $y^+ = 15.2$, $15.8$ and $18.5$: the two finer bands stay just below the peak of $\overline{u'u'}$, as in the channel. When the cycle moves, the finer scales move with it.

The celerity rises more than $\utau$. Part of the excess may come from the thermal layer, which is still developing, and the dataset does not separate its effect from that of the acceleration. The coefficient $\CT$ belongs to the record, set by the Prandtl number and the wall condition, and has to be calibrated for each; it would settle only on a fully developed thermal layer. The celerity rises with the scale, as that of the stress pattern does in the channel tracked at the same wavelengths, which suggests that the rise belongs to the pattern. The heights above rest on this: they assume the same factor on every band.

\section{A multiscale approach to flow separation}\label{sec:criteria}

This section revisits the definitions of separation and reattachment in their historical sequence (\S\ref{sec:intro}), one per subsection, and re-examines each criterion across scales through the framework of multiscale celerity. The accumulation of \citet{haller2004exact} came before the rate of \citet{sadr2024turbulent}, but the rate is read first, because the accumulation integrates it.

The celerity is a phase velocity, the speed of the pattern of a band, not of fluid parcels or any other material entity. It can be read in two ways. On the attached wall its magnitude is read, within the limits discussed in \S\ref{sec:before}. The factor of \citet{hetsroni2004} leads from the thermal to the stress pattern, and the mean velocity profile turns $\CU$ into the \emph{advection height}, the distance from the wall where $U^+(y^+) = \CU$, because from the edge of the near-wall region outwards the patterns are advected at the local mean velocity (\S\ref{sec:thermal}). This asks for a mean velocity profile, a friction velocity and a known factor. Over the recirculation the friction velocity vanishes at reattachment and the factor is not known: there the zeros of the thermal celerity $\UT$ are read instead.

The zeros are not those of the flow at the wall, but those of the flow that carries the pattern. The simplest reading takes the celerity of each band as proportional to the \emph{layer velocity}, the velocity averaged over a layer of thickness $h$ next to the wall,
\begin{equation}
  \mathbf U_T(\mathbf x;\lambda) = F(\lambda)\,\langle\mathbf u(\mathbf x)\rangle_h , \qquad
  \langle\mathbf u(\mathbf x)\rangle_h = \frac{1}{h}\int_0^{h} \mathbf u(\mathbf x,y)\,\mathrm{d}y ,
  \label{eq:depth}
\end{equation}
with $\mathbf x = (x,z)$ the position on the wall, $\mathbf u = (u,w)$ the velocity parallel to it and $\mathbf U_T = (\UT, W_T)$. The \emph{gain} $F(\lambda)$, positive and, to a first approximation, one for each band in each of the two flows, says how fast the thermal pattern travels for a given layer velocity. On the attached wall, over the depth found in the recirculation, $\UT = F\,\langle u\rangle_h = \Pran^{-1/2}\,\UU$: the factor of \citet{hetsroni2004} is the same for all bands, while $F$ changes with the band because the layer does. Over the recirculation the factor is not known, and only $F$ is obtained. Where the layer velocity vanishes the celerity vanishes too, whatever the gain, and where it is reversed the celerity is negative. The zero of each band therefore fixes the thickness of its layer on the LPT field, the \emph{effective depth} $h(\lambda)$, without knowing $F$. Once $h$ is known, $F$ is the slope of the celerity measured by the TSP against the layer velocity measured by the LPT, along the bubble, with no assumption on how the temperature records the stress. In the following $h(\lambda)$ and $F(\lambda)$ are written $h$ and $F$.

A second reading replaces the layer by a single distance from the wall, the \emph{level} $y_b(\lambda)$, written $y_b$ in the following, whose velocity the celerity follows, $\UT \propto u(x, y_b)$. Both readings are kinematic: they tie the celerity to a distance from the wall without saying how the pattern is transported, whether by advection, propagation or organised structures. The first is the picture of \citet{delalamo2009}, in which attached eddies are convected at the mean velocity averaged around their height, faster for larger eddies extending farther from the wall \citep[see also][]{cui2024variability}.

The first subsection obtains the effective depth of each band from its zero and the LPT, and compares it with the level and with the advection height. The others apply each criterion to the celerity, and read the result on that layer.

\subsection{Separation and reattachment as the zero crossing points of the wall stress in a 2D flow}\label{sec:after}

Downstream of the ramp we look for the reattachment position on each band.
\citet{prandtl1904} placed steady two-dimensional separation where the
wall shear stress $\tau_w = \mu\,\partial u/\partial y|_{y=0}~=~0$, with $\mu$
the dynamic viscosity, and $\partial\tau_w/\partial x < 0$; reattachment is the same zero with
$\partial\tau_w/\partial x > 0$. Here, the flow over the ramp is unsteady and three-dimensional, but in the mean it is nominally two-dimensional, and there the criterion applies.
Where the layer velocity vanishes, the mean $\UT$ of the band vanishes too, whatever the gain: the zero of each band needs no calibration, as \citet{miozzi2019} found on a laminar separation bubble, and locates reattachment as that band sees it.

In the 2D flow representation, for each band the streamwise celerity of all tracked points is reduced to
a profile along $x$ by its median, in each streamwise bin, over the span
and over time. The reattachment position $x_r(\lambda)$ of the band is where that
profile changes sign; like $h$ and $y_b$, it is written without its argument $\lambda$ in the following. Being a median, it is also where the forward-flow
fraction, defined by \citet{simpson1989} for the velocity and taken here
for the celerity,
\begin{equation}
  \gamma_{\rm pu}(x) = \mathrm{Prob}\{\UT(x,z,t) > 0\} ,
  \label{eq:gamma}
\end{equation}
crosses one half; it coincides to a tenth of a millimetre with the zero
of the time- and span-averaged celerity.

\begin{table}
\centering
\begin{tabular}{lcc}
\toprule
band & intensity tracker & phase tracker \\
\midrule
$4.6$~mm  & 38.84 & 38.71 \\
$9.3$~mm  & 37.20 & 37.07 \\
$18.6$~mm & 33.50 & -- \\
\bottomrule
\end{tabular}
\caption{The reattachment position $x_r$ [mm], where the median streamwise
profile of each band's celerity changes sign, per band and tracker, at $6$~ms on the whole record, $12.5$~s, after the track median filter. For the phase tracker the coarsest band has no crossing outside its edge margin, which is wider than for the intensity tracker.
}
\label{tab:ramp_xr}

\end{table}

\begin{figure}
\centering
\includegraphics[width=\textwidth]{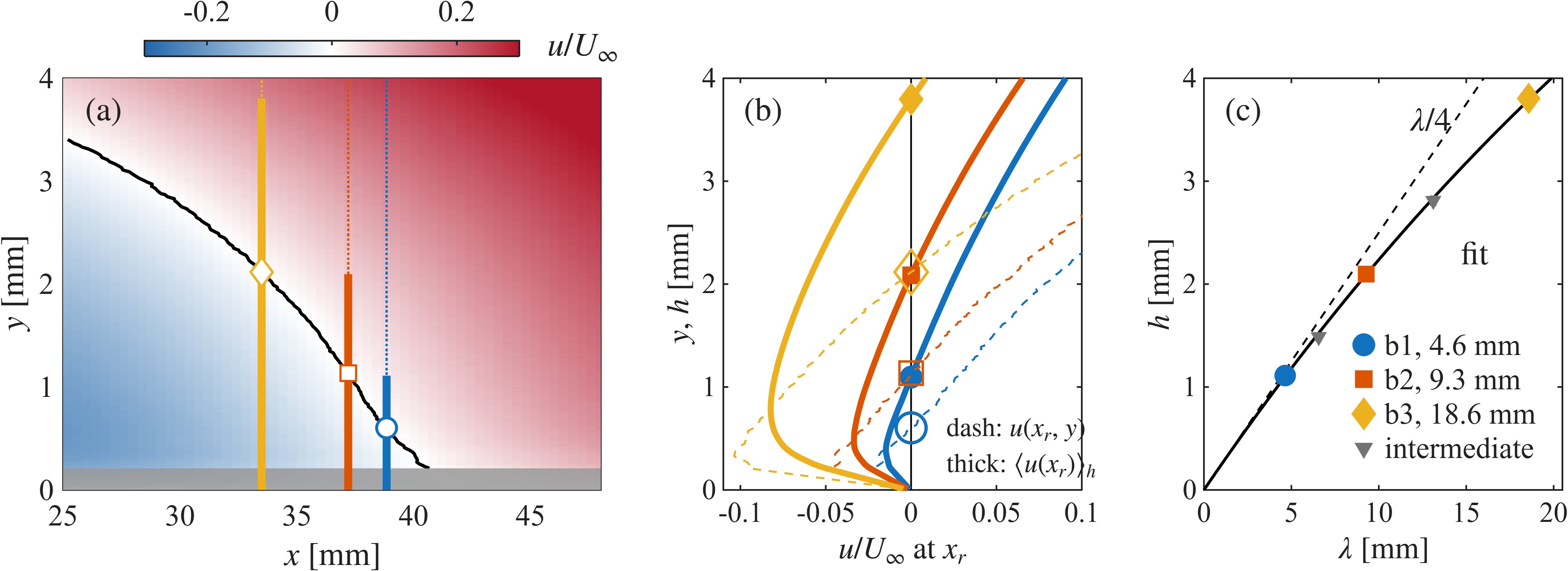}

\caption{How the effective depth of each band is obtained, on the mean LPT field. (a) The mean streamwise velocity near reattachment, with the $u = 0$ contour (black) and, in grey, below $0.2$~mm, the bins not used; at the zero $x_r$ of each band (dotted), the bar from the wall spans its effective depth $h$, and the open marker is the level $y_b$ where $u(x_r, y) = 0$. (b) At each $x_r$, the velocity profile (dashed) and its mean over a layer of thickness $h$ from the wall (thick): the depth is where the layer velocity vanishes (filled), the level where the velocity itself does (open). (c) The depths of the five bands against the wavelength, with their statistical uncertainty (block bootstrap in time of the zero, carried to $h$ on the LPT field), the law \eqref{eq:hsat} (solid) and its tangent $\lambda/4$ (dashed).}
\label{fig:depth}
\end{figure}

Each band has its own zero, and the zeros move upstream as the band coarsens: by $5.3$~mm from the finest to the coarsest (table~\ref{tab:ramp_xr}; dotted lines in figure~\ref{fig:depth}a).

Before this shift is read as a property of the flow, the measurement must be excluded as its origin. The record, $12.5$~s, spans only a limited number of the slow motions of the bubble, but fixes the mean zeros within a tenth of a millimetre. A second tracker and a correlation code \citep{thielicke2014} place the zeros of the bands they resolve in the same order. The interrogation window, the band-pass filter and the coating of the sensor could each move the zeros with the scale, and were tested one at a time: the window by widening it at fixed wavelength, the filter by imposing on real frames a displacement with the same zero on every scale, the coating by a model that overstates its delay \citep{miozzi2026part3}. None moves the zeros by more than $0.8$~mm.

None of these checks explains the shift, therefore it must come from the flow. The footprint of a band is carried by a structure that extends from the wall into the flow, and its pattern travels with the flow averaged over that extent; coarser bands are carried by structures that extend farther from the wall \citep{delalamo2009}. Over the recirculation the reversed-flow layer gets thinner towards reattachment. A band whose structure extends farther from the wall averages the reversed flow with more of the forward flow above it, and its mean turns positive further upstream. In the reading of \eqref{eq:depth}, that extent is the effective depth $h(\lambda)$ of the band, which grows with the wavelength. Reattachment read on the wall therefore depends on the scale at which it is read.

The effective depth of a band is the thickness $h$ for which the layer velocity vanishes at the zero of the band, $\langle u(x_r)\rangle_h = 0$. It is read on the mean flow above that zero, which the LPT measures (\S\ref{sec:tspdata}, figure~\ref{fig:depth}a). All band zeros lie upstream of $X_R = 40.8$~mm, where the LPT places reattachment next to the wall, so at the zero $x_r$ of each band the flow next to the wall is still reversed. Moving up from the wall at $x_r$, the layer velocity $\langle u\rangle_h$ is negative while the layer lies in the reversed flow, and turns positive once it takes in enough of the forward flow above it (figure~\ref{fig:depth}b). The thickness at which it crosses zero is $h$. Each depth is read on its own band, with no fit and no information from the other bands. The depths grow from $1.1$~mm on the finest band to $3.8$~mm on the coarsest (table~\ref{tab:bands}). Their uncertainty, $14$, $8$ and $3$ per cent from the finest band to the coarsest, combines in quadrature the statistics of the zeros, the difference between the two trackers, where both resolve the band, and the alignment of the TSP and LPT runs, about $0.25$~mm, which is the largest of the three. In this reading the depth $h$ is the thickness of the layer that carries the pattern, while the wall is the place where the signal is recorded.

Each depth is chosen so that the layer velocity vanishes at the zero of its own band: a single band therefore agrees with the reading of \eqref{eq:depth} by construction, and cannot test it. The test is at the wall. As the wavelength vanishes the depth vanishes too, and the zeros must reach the reattachment of the flow next to the wall. They do: the zeros move upstream in proportion to the wavelength, and a straight line through them reaches $\lambda = 0$ within $0.15$ to $0.35$~mm of $X_R$, measured in a different run and with a different technique, a discrepancy comparable to the accuracy with which the two setups are aligned. There the wall pressure also ends its steep recovery (figure~\ref{fig:cp}b). The test is necessary, not sufficient: any bias proportional to the scale and vanishing with it would pass it too. The averaging of the filter over its support is such a bias, but it is too small to produce the shift: on real frames displaced by a field with a known zero it moves the zeros by less than $0.7$~mm.

The depths of the five bands, the three of table~\ref{tab:bands} and two intermediate ones, lie on one smooth function of the wavelength (figure~\ref{fig:depth}c). This follows from the smooth change of the zeros and of the reversed-flow wedge, and describes this bubble rather than testing the reading. A saturating law with one fitted constant,
\begin{equation}
  h = h_\infty\left[1 - \exp\left(-\frac{\lambda}{4h_\infty}\right)\right], \qquad h_\infty = 11.0~\mathrm{mm},
  \label{eq:hsat}
\end{equation}
follows all five within their uncertainty. The factor four is imposed; $h_\infty$ alone is fitted. It lies above the bubble and only describes how the law bends over the bands measured. Its tangent at small scales is $\lambda/4$: the effective depth of the finest bands is about a quarter of their wavelength, $0.25 \pm 0.04$, and that of coarser bands proportionally less. The reason is geometric. The zero of each band moves upstream of $X_R$ in proportion to its wavelength, while the reversed-flow layer thickens more and more slowly away from reattachment, so equal steps along the wall give smaller and smaller steps in depth.

The gain $F$ (table~\ref{tab:bands}) is $0.27$ to $0.36$ in the bubble and grows with the band: the thermal pattern travels at about a third of its layer velocity. On the attached wall it falls with the band, from $0.29$ to $0.25$: the footprint is not related to its layer in the same way over the two flows, and the local gain changes along the bubble as well (\S\ref{sec:rate}). This work does not identify the mechanism. How fast the stress pattern travels does not follow from it, because the factor between the thermal and the stress pattern is known only on the attached wall.

The zeros fix one distance per band, but not its meaning: they are as compatible with a level as with a layer. Read as a level, they give $y_b$, taken where the mean velocity vanishes above each band's zero (open markers in figure~\ref{fig:depth}). The level lies at about half the effective depth, and along $x$ the celerity follows it as closely as it follows the layer. The zeros therefore fix the distance of each band from the wall and its growth with the scale, but not whether it is a layer or a level; between the two readings it changes by a factor of two. The rest of this section uses the layer.

\begin{figure}
\centering
\includegraphics[width=.55\textwidth]{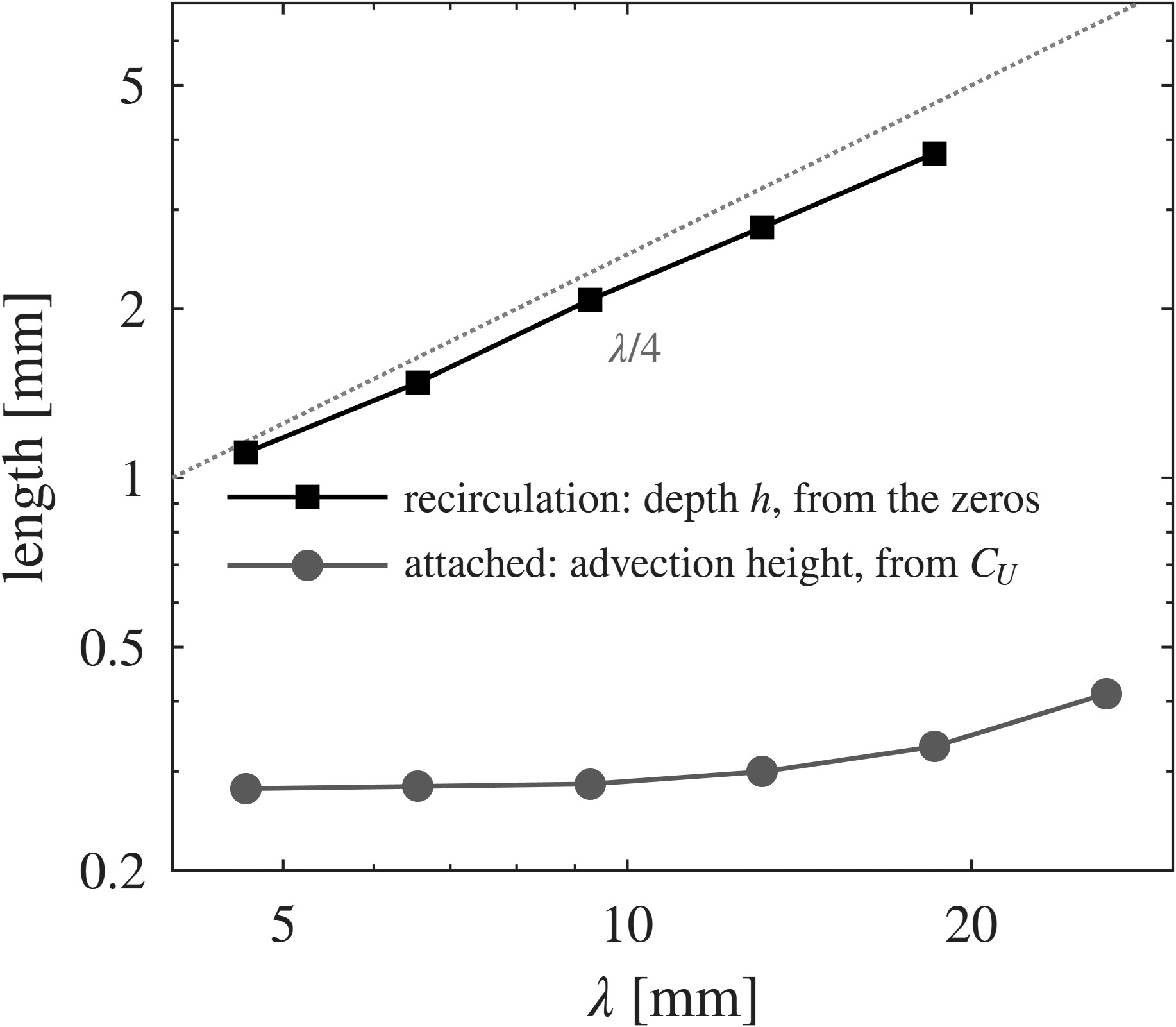}

\caption{The distance from the wall attached to each band on the two sides of the ramp, from two different readings.
Over the recirculation (squares), the effective depth $h$, matched to the zero of each band
(table~\ref{tab:bands}). On the attached wall (circles), the advection height, where the mean velocity of the LPT
equals $\CU\,\utau$ (figure~\ref{fig:lut}). Dotted, $\lambda/4$.}
\label{fig:hcmp}
\end{figure}

The effective depth should not be confused with the advection height of \S\ref{sec:before}, although both are distances from the wall attached to a band. The advection height comes from the magnitude of the celerity on the attached wall, and says where the stress pattern travels. The effective depth comes from the zeros over the recirculation, and says how much of the flow above the wall the band follows. They also change differently with the scale (figure~\ref{fig:hcmp}). From the finest to the coarsest of the three bands, the advection height grows by less than a fifth, held by the near-wall cycle, while the effective depth grows more than three times, almost in proportion to the wavelength.

\begin{table}
\centering
\footnotesize
\begin{tabular}{lccccccc}
\toprule
band & $x_r$ [mm] & $h$ [mm] & $h/\ell_p$ & $F$, bubble / attached & rate min. [mm] & $\gamma_{\rm pu}$, region & trough [mm] \\
\midrule
b1, $4.6$~mm  & 38.8 & 1.11 & 20 & 0.27 / 0.29 & $33.7 \pm 0.3$ & 0.22 & 37.2 \\
b2, $9.3$~mm  & 37.2 & 2.10 & 38 & 0.30 / 0.26 & $36.6 \pm 0.4$ & 0.55 & 37.2 \\
b3, $18.6$~mm & 33.5 & 3.81 & 70 & 0.36 / 0.25 & $38.4 \pm 0.3$ & 0.79 & 34.9 \\
\bottomrule
\end{tabular}
\caption{The elements per band over the recirculation, intensity tracker at
$6$~ms. $x_r$, the zero of the mean celerity (\S\ref{sec:after}), against
$X_R = 40.8$~mm from the LPT; $h$, the effective depth of \eqref{eq:depth},
measured with the LPT, and in units of the pressure viscous length
$\ell_p$ (\S\ref{sec:rate}); $F$, the gain of \eqref{eq:depth}, in the bubble
and on the attached wall, with the LPT velocity multiplied by $1.1$, the ratio of the free-stream speeds of the two runs; the position of the minimum
of the mean rate $\dot\rho_T$ \eqref{eq:repulsion}, with its block-bootstrap uncertainty, and the forward-flow
fraction \eqref{eq:gamma} averaged over the region where the rate is within five per cent of its minimum (\S\ref{sec:rate}); the trough of
$\Lambda_{t_\mathrm{w}}$ at $t_\mathrm{w} = 0.3$~s, before it converges on $x_r$ (\S\ref{sec:lagrangian}).
}
\label{tab:bands}

\end{table}

\subsection{Separation and reattachment as the manifolds of divergence and convergence of the wall-stress topology}\label{sec:topology}
In 3D flows the celerity has two components, $\mathbf{U}_T = (\UT, W_T)$ and, as
a vector field on the wall, it has a topology \citep{lighthill1963,tobak1982,chong1990,delery2013}, the framework of the exact
theory of separation \citep{surana2006}.
\begin{figure}
	\centering
	\includegraphics[width=\textwidth]{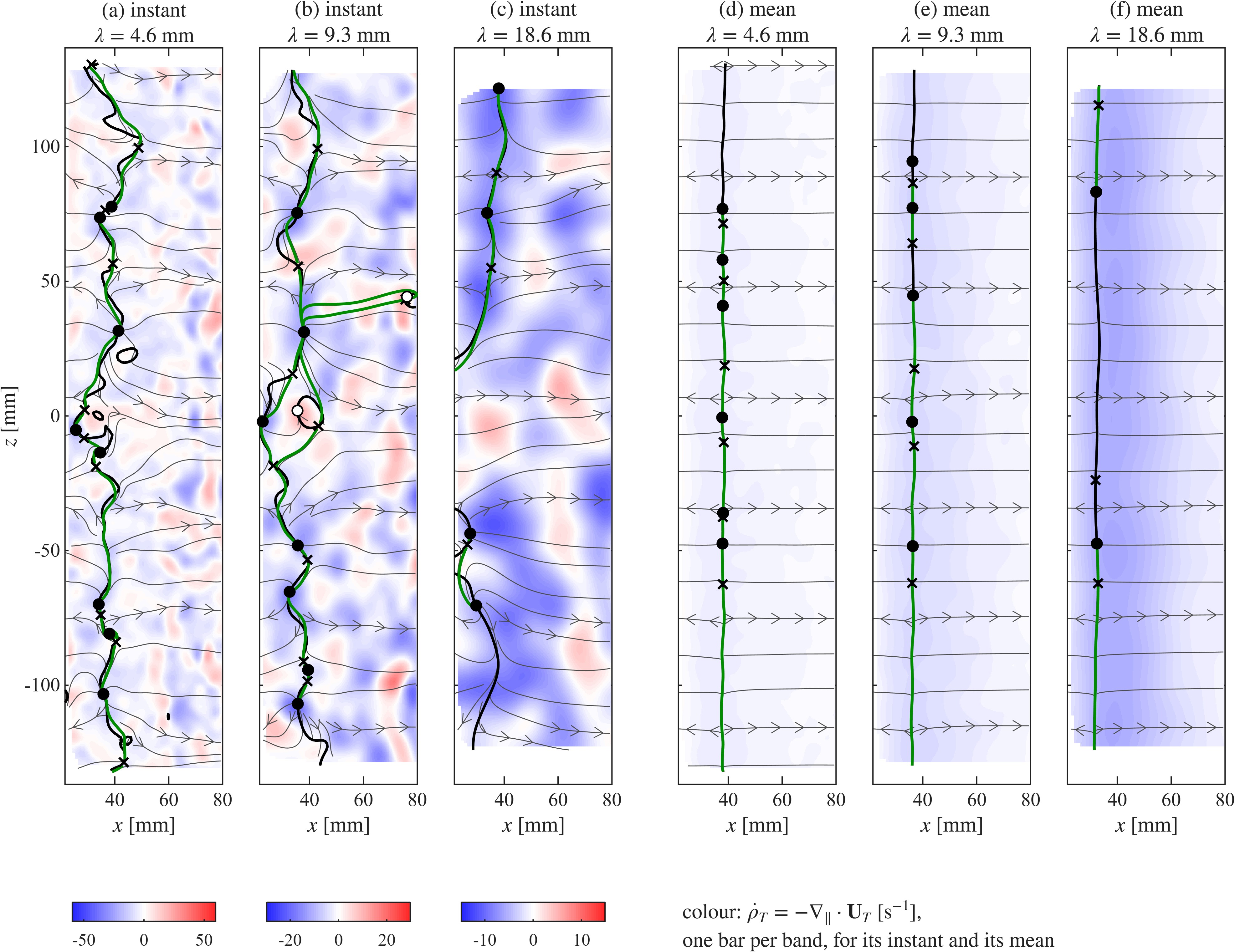}

	\caption{The celerity of the thermal footprint on the downstream dataset, across reattachment,
		shown as a vector field on the wall at one instant (a--c) and in the time
		mean (d--f), on the three bands of the intensity tracker at $6$~ms, track
		median filter over $\pm15$~ms; grid of $1.16$~mm, derivatives by centred differences, points where less than half of the smoothing kernel holds data discarded.
		Streamlines of $(U_T, W_T)$; the line $U_T = 0$ in black; saddles
		($\times$), source nodes or foci ($\bullet$) and sink nodes or foci
		($\circ$) of the field; in green, the stable manifolds of the saddles,
		integrated backward in time from each saddle (where they run from sources
		to saddles they are the reattachment lines of the exact theory of 3D separation); colour, the
		wall-tangent divergence with its sign reversed, $\dot\rho_T = -\nabla_\parallel\cdot
		\mathbf{U}_T$, proportional to the wall-normal stretching averaged over the
		band's effective depth, \eqref{eq:repulsion} (red repels, blue attracts; one colour bar per band, shared by its instant and its mean, range scaled as $1/\lambda$). Flow from left; the ramp shoulder is at
		$x = 0$. Movie~1 shows the broadband field over
		$1.8$~s, at $1$~kHz.
	}
	\label{fig:topology}
\end{figure}

At each instant the celerity of a band's features is interpolated onto a regular grid by Natural Neighbours \citep{miozzi2005} and smoothed over a quarter of the wavelength. Figure~\ref{fig:topology} shows the downstream dataset at one instant (panels \emph{a--c}) and in the time mean (\emph{d--f}); Movie~1 of the supplementary material shows the evolution of the broadband field over $1.8$~s. On every band a zero line runs across the span. On the two finer bands it carries saddles and source nodes joined by the saddles' stable manifolds: the reattachment line of the exact theory, a chain of manifolds diverging from nodes to saddles, in the form \citet{miozzi2019} found on the reattachment line of a laminar separation bubble. On the coarsest band the line is smoother and its critical points are sparser: an instant carries on average about $22$, $14$ and $7$ of them, from the finest band to the coarsest. The time mean keeps the same skeleton with fewer points, and at nearly every instant the lines keep the order of the bands (\S\ref{sec:lagrangian}).

Any smooth field whose mean changes sign along the wall has a zero line, with saddles and nodes along it. To tell what belongs to the flow, the field of each band is compared with surrogates that keep its mean, its spectra and its sampling, but give the fluctuation random phases. The alternation of saddles and nodes along the line is mostly generic: the surrogates show it nearly as often, with nearly as many points. What sets the measured field of the two finer bands apart, clearly on the finest and less so on the second, is what happens away from the line, where the surrogates hold four to five times as many points. In the flow, the critical points of these bands gather on the line. On the coarsest band the field and its surrogates do not differ.

This is the topology of the thermal celerity, the velocity of the thermal pattern, not of the fluid. It is also that of the layer velocity if \eqref{eq:depth} holds at every instant, with one positive gain for the two components, $\mathbf U_T = F\,\langle\mathbf u\rangle_h$, now allowed to vary, $F(x,z,t) > 0$. Such a gain changes the speed along the streamlines, not the streamlines: the critical points, their type and the manifolds that join them are the same. At a critical point $\langle\mathbf u\rangle_h = 0$, the gradient of the gain drops out,
\begin{equation}
  \nabla_\parallel\mathbf U_T = F\,\nabla_\parallel\langle\mathbf u\rangle_h , \qquad
  \nabla_\parallel\!\cdot\mathbf U_T = F\,\nabla_\parallel\!\cdot\langle\mathbf u\rangle_h ,
  \label{eq:cpfactor}
\end{equation}
and the gain only scales the eigenvalues, the rates themselves. If the spanwise component had a gain of its own, only the saddles would be sure to keep their type.

The hypothesis is that \eqref{eq:depth} holds at every instant. In the mean it is supported by the zeros (\S\ref{sec:after}) and, with a gain that changes slowly along the bubble, by the rate (\S\ref{sec:rate}). At an instant the evidence is indirect. In a canonical wall layer, above $y^+\approx 10$--$15$, perturbations travel at the local mean velocity, and only closer to the wall are they faster, carried by structures that reach farther out \citep{kim1993,delalamo2009}. Over the recirculation the TSP and the LPT come from separate runs and are compared through their statistics. The Reynolds stresses of the LPT set an upper bound to how far the zero of the layer velocity can wander along $x$. The zeros of the three bands stay below it, wandering by about half of the bound on each band: this agrees with the hypothesis but does not prove it. A test instant by instant needs the two measurements taken together.

\begin{figure}
\centering
\includegraphics[width=\textwidth]{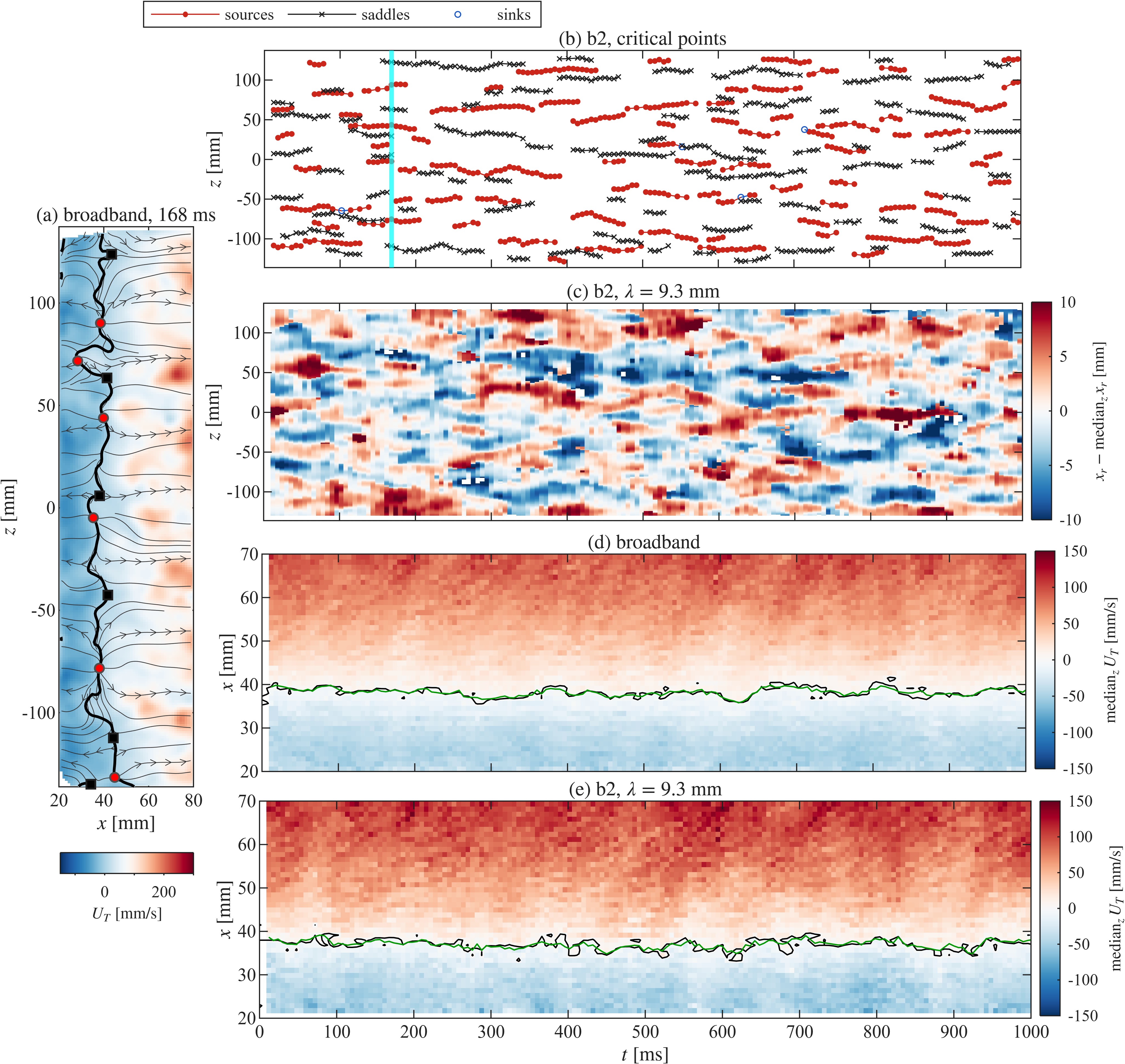}

\caption{The zero line $U_T = 0$ of the downstream dataset in space and time,
for the broadband field and the second band; celerity through the track median
filter over $\pm15$~ms. (a) The broadband field at one instant:
colour, $U_T$; streamlines of $(U_T, W_T)$; black, the line $U_T = 0$, with
the saddles (\scalebox{0.5}{$\blacksquare$}) and nodes (\textcolor{red}{$\bullet$}) within $3$~mm of it. (b) The spanwise position of the critical points of $b_2$ over $1$~s: sources (red dots), saddles (crosses) and the few sinks (blue circles); only the points that could be followed in time are shown. Cyan, the instant of (a). (c) The streamwise position of the zero line of $b_2$ at each $z$ and instant, measured from its spanwise median (colour). (d, e) The spanwise median of $U_T$
at each $x$ and instant (colour), for the broadband field (d) and $b_2$ (e): its zero (black) and the spanwise median
of the zero line (green).
}
\label{fig:zt}
\end{figure}

Figure~\ref{fig:zt} follows the zero line of the broadband field and of the second band in time. Along the span the line is wavy: it bulges downstream at the saddles and falls back at the nodes, with no regular period. Its spanwise spectrum, averaged in time, peaks in premultiplied form at about two boundary-layer thicknesses. The structures that leave the traces are narrower: the spanwise spectra of the wall temperature and of the near-wall wall-normal velocity peak at wavelengths about three to four times shorter at reattachment \citep{costantini2026ramp}. The line therefore follows groups of these structures, not single ones. Its pattern lasts about $0.33$~s, the first zero of its time autocorrelation, and does not drift along the span. Single critical points live shorter, about $40$~ms, and are born again close to where they were: the reattachment line outlives the points that make it.

\subsection{Separation and reattachment as the locations of maximum rate of repulsion/attraction of material surfaces, in the mean}\label{sec:rate}

In the framework of \citet{haller2004exact}, separation is the material surface that the flow repels from the wall. The \emph{rate of repulsion/attraction}, $\dot\rho$, in the following the rate, measures how fast a material surface parallel to the wall, at a distance $y$, is pushed away from it, $\dot\rho > 0$, or drawn towards it, $\dot\rho < 0$. It is an Eulerian quantity, read at fixed points of the wall. \citet{sadr2024turbulent} take its short-time limit at the wall, where no-slip and continuity turn it into the divergence of the wall shear stress $(\tau_x, \tau_z)$,
\begin{equation}
  \dot\rho \;\approx\; y\,\frac{\partial^2 v}{\partial y^2}\bigg|_{0} ,
  \qquad
  \frac{\partial^2 v}{\partial y^2}\bigg|_{0}
  \;=\; -\frac{1}{\mu}\left(\frac{\partial\tau_x}{\partial x}
  + \frac{\partial\tau_z}{\partial z}\right) .
  \label{eq:sadr}
\end{equation}
The TSP does not give the stress at every point and instant; it gives the thermal
celerity, proportional through \eqref{eq:depth} to the velocity averaged
over the band's effective depth. If the gain of \eqref{eq:depth} does not change along the wall,
continuity turns the divergence of the celerity into the same rate,
averaged over that effective depth, the \emph{thermal rate of repulsion/attraction},
\begin{equation}
  \dot\rho_T \equiv -\nabla_\parallel\!\cdot\mathbf{U}_T
  \;\propto\; \frac{v(h)}{h}
  \;=\; \frac{1}{h}\int_0^h \frac{\partial v}{\partial y}\,\mathrm{d}y ,
  \label{eq:repulsion}
\end{equation}
which is proportional to \eqref{eq:sadr} as $h \to 0$. The colour of figure~\ref{fig:topology} shows $\dot\rho_T$ on each band.

In the mean, the LPT supports this reading. Along the bubble the thermal rate of each band follows $v(h)/h$, taken at the band's effective depth, with a correlation above $0.8$, and the slope of the one against the other gives the gain found from the celerity (table~\ref{tab:bands}) within about ten per cent. The sign and the shape of the rate along the wall need no gain. Its magnitude does, and a wall image alone would have to borrow the gain from the attached wall, where it is different.

Around reattachment the rate is negative on every band: the shear layer turns towards the wall and brings fluid down to it. Its minimum is broad: the rate stays within five per cent of it over $6$ to $9$~mm, and marks a region rather than a position. The zeros of the celerity are sharp, and they mark a different event. A zero is where the reversed flow in the layer balances the forward flow above it; the minimum of the rate is where the fluid comes down fastest.

The two events do not move together with the scale. In the LPT the fluid comes down fastest at about $36$~mm whatever the depth of the layer, because $v(h)/h$ hardly depends on $h$. The zeros instead move upstream as the scale grows, because the reversed flow fills a wedge that thickens upstream (figure~\ref{fig:depth}a), and a deeper layer balances it further upstream. They therefore cross the region: the zero lies downstream of it on the finest band and upstream of it on the coarsest. Where the fluid comes down fastest, the thin layer of the finest band still moves upstream, while the thick layer of the coarsest already moves forward. The minima read on the wall lie on either side of $36$~mm, and from the finest band to the coarsest they move downstream by about $5$~mm. This shift does not belong to the layer: the gain changes along the bubble by one to two per cent per millimetre, enough to displace the minimum of so broad a profile by millimetres, and on the coarsest band the averaging over the wavelength adds to it. It leaves the zero of each band on the same side of the minimum. A line is recovered by accumulating the rate along the paths (\S\ref{sec:lagrangian}).

\citet{sadr2024turbulent} find the mean rate peaking upstream of the separation, on the attached side, where almost all the flow moves forward. At reattachment the side depends on the scale: read on each band's own celerity, the forward-flow fraction over the region goes from about a fifth on the finest band to four fifths on the coarsest. The comparison is between different quantities, because their rate is that of the wall stress and ours that of a layer. Whether separation and reattachment differ in this respect within one flow cannot be decided here: the separation, at the ramp's shoulder, lies outside the paint.

How close the thermal rate comes to the wall form \eqref{eq:sadr} depends on the depth of the layer. The wall form holds only where $u$ and $w$ still grow linearly with $y$, and $v$, by continuity, as $y^2$. Near reattachment the friction vanishes and the pressure rises (figure~\ref{fig:cp}b), and the wall layer takes its scales from the pressure gradient \citep{stratford1959}: the velocity $u_p = (\nu\,\mathrm{d}p/\mathrm{d}x/\rho)^{1/3}$, with $\rho$ the density of water, and the pressure viscous length $\ell_p = \nu/u_p$, the counterparts of $u_\tau$ and of the viscous length. Here $\ell_p \approx 55\,\mu$m, and the effective depths of the bands are $20$ to $70\,\ell_p$. At these depths the LPT shows $v$ growing linearly with $y$: the bands measure the rate of a layer, not its value at the wall. Reaching the wall form needs bands fine enough to keep their layer within a few $\ell_p$ of the wall (\S\ref{sec:discussion}).

This dataset therefore gives the rate in the mean. At a single instant its magnitude cannot be measured at these scales, but its sign can, at the critical points: by \eqref{eq:cpfactor} the divergence there has the sign of that of the layer velocity, whatever the gain. The source nodes on the zero line (\S\ref{sec:topology}) are then the places where, at that instant, the fluid is brought down to the wall.

\subsection{Separation and reattachment as the accumulation of repulsion and attraction over a finite time}\label{sec:lagrangian}

The rate locates only the region of reattachment. The second view of \citet{sadr2024turbulent} accumulates it along fluid paths over a finite time, after \citet{haller2004exact}: reattachment is then a line that draws fluid towards the wall, a separation line in reversed time. Here the rate is accumulated along the paths of the celerity, band by band. The accumulation averages out the fluctuations that hide the rate at a single instant.

A tracer starts from the position $\mathbf{x}_0$ at the instant $t_k$ and follows the celerity field of the band,
\begin{equation}
  \frac{\mathrm{d}\mathbf{x}}{\mathrm{d}t} = \mathbf{U}_T(\mathbf{x}, t) , \qquad
  \mathbf{x}(t_k;\mathbf{x}_0,t_k) = \mathbf{x}_0 .
  \label{eq:paths}
\end{equation}
The rate \eqref{eq:repulsion}, accumulated along its path over a time window $t_\mathrm{w}$, is
\begin{equation}
  \Lambda_{t_\mathrm{w}}(\mathbf{x}_0, t_k) = \int_{t_k}^{t_k + t_\mathrm{w}} \dot\rho_T\bigl(\mathbf{x}(t;\mathbf{x}_0,t_k),\, t\bigr)\,\mathrm{d}t ,
  \label{eq:lambda}
\end{equation}
a field over the starting positions for each starting instant.

Its value has a direct meaning. A material layer between the wall and a height $\eta$ thins or thickens as $\mathrm{d}\eta/\mathrm{d}t = v(\eta)$. Over the depths of the bands $v(\eta)/\eta$ hardly depends on $\eta$ (\S\ref{sec:rate}), so $v(h)/h$ is also the relative rate of change of the material layer that starts at $\eta(t_k) = h$. Its integral along a path is $\ln[\eta(t_k + t_\mathrm{w})/\eta(t_k)]$: a value of $-1$ means that the layer is squeezed towards the wall by a factor $e$. This holds in the mean, and the gain enters through time. The tracers move at $F$ times the velocity of the layer and accumulate $F$ times its rate, so a window $t_\mathrm{w}$ on the wall image corresponds to a time $F\,t_\mathrm{w}$ in the fluid, about a third of it.

\begin{figure}
	\centering
	\includegraphics[width=\textwidth]{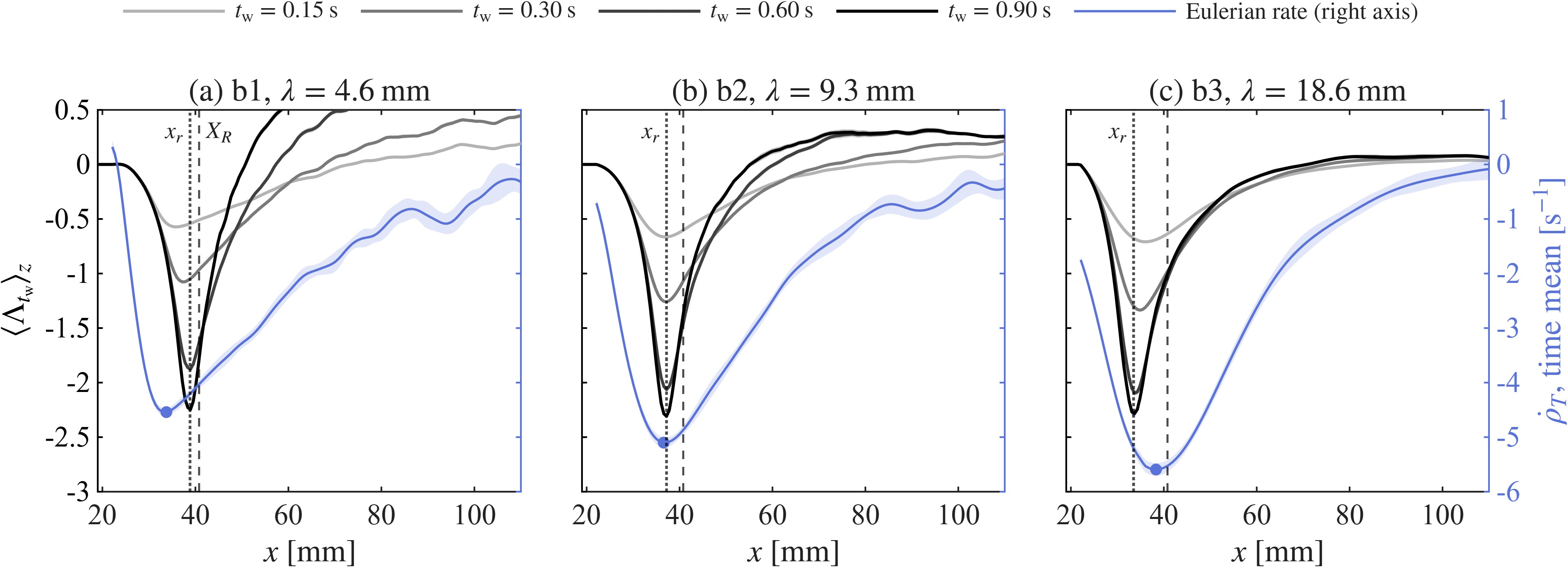}

	\caption{The normal attraction accumulated along the celerity on the
		downstream dataset, \eqref{eq:lambda}: intensity tracker at $6$~ms,
		paths by a fourth-order Runge--Kutta scheme with a step of $6$~ms,
		celerity through the track median filter over $\pm15$~ms. (a) b1,
		(b) b2 and (c) b3: the spanwise mean of $\Lambda_{t_\mathrm{w}}$ against
		the seeding position, for the four windows $t_\mathrm{w} = 0.15$, $0.3$,
		$0.6$ and $0.9$~s (light to dark), averaged over reference instants $t_k$
		$0.15$~s apart; dotted, the band's Eulerian zero $x_r$; dashed, the LPT
		reattachment $X_R$ of \citet{costantini2026ramp}; in blue, on the right
		axis, the time mean of the Eulerian rate
		$\dot\rho_T$. Shaded, one standard deviation of a block bootstrap over the reference instants, in blocks of six; the blue dot and bar, the minimum of the rate and its bootstrap standard deviation (table~\ref{tab:bands}). The trough is the Lagrangian
		reattachment line: it narrows as $t_\mathrm{w}$ grows and lies within $1.6$~mm of $x_r$ once $t_\mathrm{w} \ge 0.3$~s, within $0.2$~mm once $t_\mathrm{w} \ge 0.6$~s. Tracers that leave the
		field keep the value accumulated up to their exit.
	}
	\label{fig:lagrangian}
\end{figure}

\begin{figure}
\centering
\includegraphics[width=.75\textwidth]{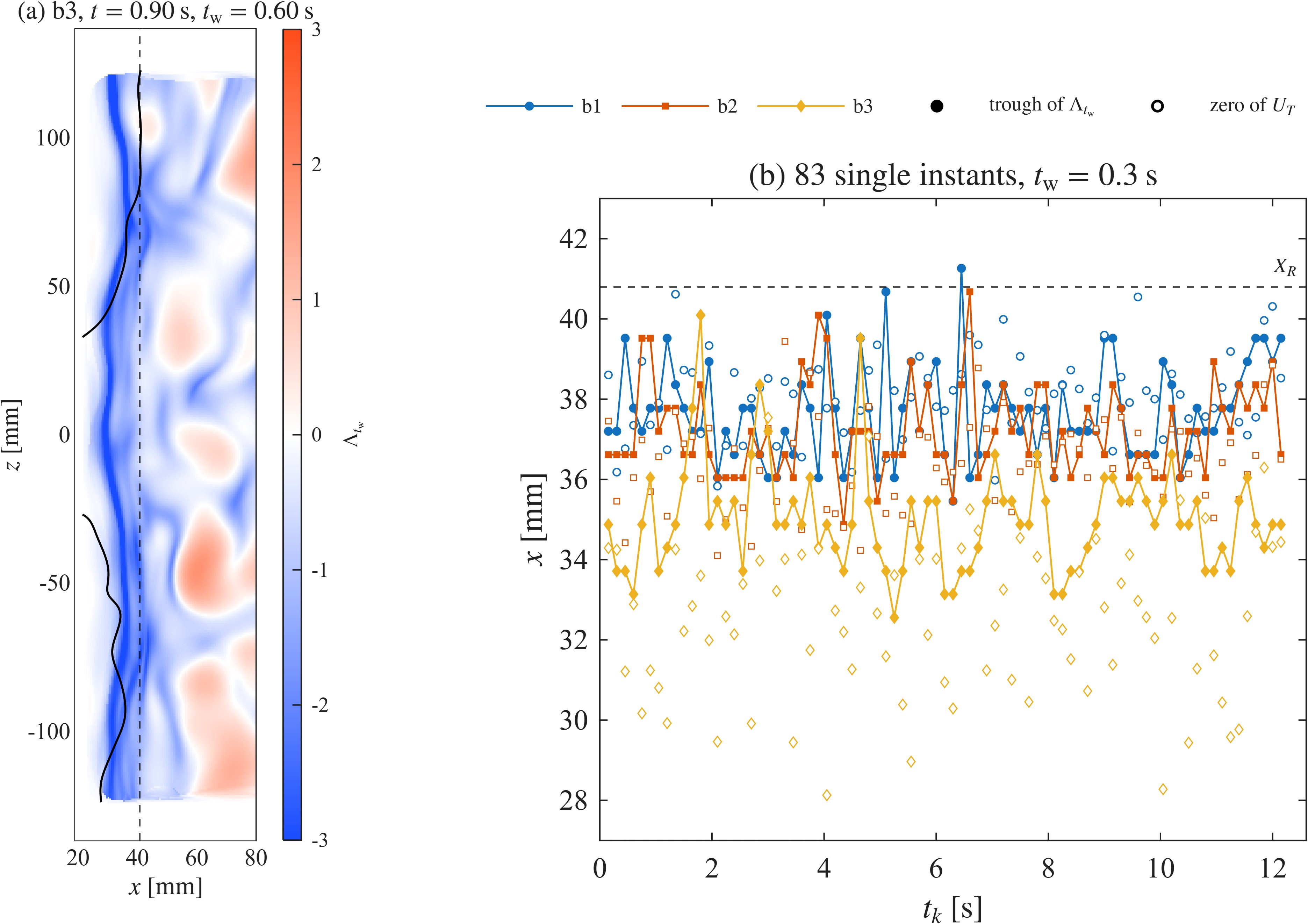}

\caption{The normal attraction accumulated along the celerity at single
instants, as in figure~\ref{fig:lagrangian}. (a) The map of
$\Lambda_{t_\mathrm{w}}$ on b3 from the instant $t_k = 0.9$~s, with
$t_\mathrm{w} = 0.6$~s, the instantaneous zero line $U_T = 0$ (black) and
$X_R$ (dashed); blue attracts, red repels, white is neutral. (b) At the $83$ reference instants, $0.15$~s apart, the trough of the spanwise mean of
$\Lambda_{t_\mathrm{w}}$ for $t_\mathrm{w} = 0.3$~s (filled) and the
instantaneous zero of $U_T$ (open), on the three bands.
}
\label{fig:lagmap}
\end{figure}

The attraction accumulates where the rate is negative and the tracers stay longest. In a steady field this place is the zero line, where the celerity vanishes. In an unsteady one it need not be: the zero line moves, and the tracers that start on it can be carried away. \citet{sadr2024turbulent} place the line of a laminar bubble upstream of the mean Prandtl line (their figure~6), and do not locate one for their turbulent bubble. Here the trough of $\Lambda_{t_\mathrm{w}}$, computed without knowing the zeros, narrows as the window grows and converges on the mean zero of each band, within $0.2$~mm from $t_\mathrm{w} = 0.6$~s on (figure~\ref{fig:lagrangian}). The window links the two views. Over a short one the tracers hardly move, and $\Lambda_{t_\mathrm{w}}/t_\mathrm{w}$ is the Eulerian rate; as it grows, the trough leaves the minimum of the rate and settles on the zero, moving downstream on the finest band and upstream on the coarsest. The trough is the Lagrangian reattachment line of the band: the accumulation finds reattachment from the motion alone, scale by scale, in an unsteady turbulent flow. Once converged, the lines move upstream as the scale grows, like the zeros, while the minima of the rate move downstream (\S\ref{sec:rate}). At a single instant the trough winds across the span close to the zero line (figure~\ref{fig:lagmap}a), and the zeros keep the order of the bands at $79$ of the $81$ instants where all three are found (figure~\ref{fig:lagmap}b).

The accumulation also gives the strength of the attraction on the line. The fluid comes down fastest elsewhere, at the minimum of the rate, but the paths cross that place, while on the line they stay. At $t_\mathrm{w} = 0.3$~s, $\Lambda_{t_\mathrm{w}}$ on the line is $-1.1$ to $-1.3$: the line squeezes its layer by a factor of $3$ to $4$ in about $0.1$~s of the fluid's time. On the finest and the coarsest band, where the two places are apart, this is more than at the minimum of the rate. The accumulated line thus carries a magnitude, which the zero does not, at the position of the zero, which the minimum of the rate does not.

Only the forward paths give the line. In the wall plane the celerity leaves it on both sides, so every reversed path ends on the zero, and the direction along which the fluid would leave the wall in reversed time, normal to it, is not in the image.

\section{Range of scales and requirements of the measurement}\label{sec:discussion}

The flow itself bounds the scales that can be read, at both ends. A scale leaves a footprint only if its layer reaches the wall, so its effective depth cannot exceed the bubble: with depths of a quarter of the wavelength or less (\S\ref{sec:after}), a bubble $8$~mm high admits wavelengths of at least $32$~mm. At the other end, a band measures the wall form of the rate only if its layer stays within a few $\ell_p$ of the wall, which takes wavelengths of $15\,\ell_p$ for a layer to $30\,\ell_p$ for a level, about $1$~mm here. Between the two lies a factor of at least thirty, of which this dataset covers a factor of four, from $4.6$ to $18.6$~mm. What is missing is mostly the fine end.

The fine scales are where a wall image would reach the wall itself. Their rate would no longer be that of a layer but that of the wall stress, the quantity of \citet{sadr2024turbulent}. At a single instant the celerity measured here does not give it. Finer bands may, and the amplitude of the temperature fluctuation offers a second way. Next to the wall the temperature fluctuation follows the streamwise velocity fluctuation, and with it the stress \citep{kong2000direct,xia2023thesis}, though less closely on a wall at constant heat flux than on an isothermal one \citep{kong2000direct}: an instantaneous form of the Reynolds analogy. The amplitude would then give the stress scale by scale, and its divergence the wall form of the rate, up to a factor. Whether the analogy holds in water remains to be tested. Already at $\Pran = 5$, on an isothermal wall, the correlation between the wall heat flux and the stress weakens and its peak moves downstream \citep{kim2023interpretable}; the case of $\Pran \approx 7$ under constant flux, and that of the derivatives of the stress, are open.

Reaching these scales sets conditions on the whole measurement; written in $\ell_p$, which the pressure gradient fixes, they carry over to other separating and reattaching flows. The pixel must be about an eighth of the wavelength. The frame rate must keep the displacement between the two frames of a pair below a quarter of the wavelength, over an interval long enough for the temporal filter not to correlate their noise: $2$ to $5$~kHz for a band of $1$~mm here. The coating must respond at the frequencies of the band; its effect on the celerity is quantified in \citet{miozzi2026part3}. Finally, the signal must stand above the noise at the frequency with which the pattern of the band passes, $|\UT|/\lambda$. This condition is the hardest: in the unfiltered frames of this dataset the signal falls to the noise at about $35$~Hz, against the $100$ to $250$~Hz of a $1$~mm band.

Two limits of this dataset bear on the results. The thermal coefficient $\CT$ rests on the $\cf$ of a RANS simulation in air, which the LPT checks only next to the shoulder; a stress measurement along the attached stretch would anchor it. The recirculation does not need it, since its zeros carry no coefficient. The field of view is the second: near its edge a band is computed partly from the padding of its filter, and its celerity is discarded. A field extending further upstream of reattachment would admit coarser bands, up to the limit set by the bubble.

The last question lies above the wall. The material spike of \citet{serra2018exact}, which leaves the wall along the shear layer, crosses the reversed-flow layer that the bands sample at measured effective depths. Whether the lines of the bands trace its backbone can be answered only by instantaneous velocity fields resolved close to the wall: the LPT used here is reliable only from $0.2$~mm up, nearly four times $\ell_p$.

\section{Conclusions}\label{sec:conclusions}

A wall image was expected to say little about the flow above it, and less about separation, whose recently updated criteria have moved from the wall into the flow. The celerity of the footprint, resolved by scale, changes this, because each scale travels with a layer of the flow above the wall. What can be read from it depends on the flow.

On the attached wall the magnitude of the celerity is read. The factor of \citet{hetsroni2004} leads from the temperature to the stress, and the mean velocity profile turns the celerity into a height. The finer scales travel within the near-wall cycle, as in a turbulent channel, even where the favourable gradient before the ramp moves the cycle away from the wall in wall units; the coarser ones travel further out, and the coarsest, whose wavelength exceeds the boundary-layer thickness, above the cycle.

Over the recirculation the profile changes sign across the layers that the scales see, and the zeros are read instead. A zero requires neither a profile nor a coefficient. Each scale has its own, further upstream as the scale grows, and as the scale vanishes the zeros converge to the reattachment measured next to the wall. Given the mean flow, each zero fixes a distance from the wall: on the finest scales about a quarter of the wavelength if the scale follows a layer, half of that if it follows a single level. The dataset fixes how it grows with the scale, not the mechanism behind it.

Reattachment, a point for \citet{prandtl1904} and a line for \citet{lighthill1963}, thus becomes a family ordered by scale, and the later criteria can be set side by side on it. They do not all answer the same question. The topology of the celerity shows, at each instant, the reattachment line of the exact theory, and on the finer scales the critical points gather on it more than in a random field with the same spectra. The rate of repulsion/attraction says where the fluid comes down to the wall. In the mean flow this happens fastest in a region that stays in place whatever the depth of the layer, while the zeros cross it as the scale grows. Reattachment therefore lies downstream of that region on the finest scale and upstream of it on the coarsest, whereas at separation the rate peaks on the attached side \citep{sadr2024turbulent}. The accumulation of the rate along the paths finds the line of each scale without knowing its zero, and converges on it; it also says how strongly the fluid is squeezed against the wall there.

At a single instant the celerity measured here gives the sign of the rate at the critical points, not its magnitude. This limit belongs to the dataset, not to the method: finer bands, or the amplitude of the temperature fluctuation, may overcome it (\S\ref{sec:discussion}). Within this limit, the bands of a single wall image, stacked by depth, give a quasi-three-dimensional representation of reattachment, one layer per scale: once the mean flow is known, an image of the wall becomes an image of the flow next to it.

\appendix
\section{Nomenclature}\label{app:nomenclature}
Table~\ref{tab:nomenclature} collects the symbols of the celerity and of
its reading over the recirculation, with the place where each is defined.

\begin{table}[h]
{\footnotesize
\begin{center}
\begin{tabular}{lll}
\hline
symbol & meaning & defined in \\
\hline
\multicolumn{3}{l}{\emph{celerities and coefficients}} \\
$\UT$ & celerity of the thermal footprint of a band & \S\ref{sec:before} \\
$\UU$ & celerity of the stress pattern & \eqref{eq:closure} \\
$\utau$ & friction velocity; $47.9$~mm\,s$^{-1}$ at $x = -97.5$~mm & \S\ref{sec:before} \\
$\ell_\nu$ & viscous length $\nu/\utau$, $21.5\,\mu$m; a superscript $+$ denotes wall units & \S\ref{sec:intro} \\
$\CU = \UU/\utau$ & coefficient of the stress pattern & \eqref{eq:closure} \\
$\CT = \UT/\utau$ & coefficient of the thermal footprint & \S\ref{sec:before} \\
$\Pran$ & Prandtl number, $7.2$; on the attached wall, at constant heat flux, $\CU = \CT\,\Pran^{1/2}$ & \S\ref{sec:before} \\
$F$ & gain of the thermal celerity on the layer velocity, $\mathbf U_T = F\,\langle\mathbf u\rangle_h$; & \eqref{eq:depth}, \eqref{eq:cpfactor} \\
    & measured with the LPT, without using $\Pran$ & \\
\multicolumn{3}{l}{\emph{scales and positions}} \\
$\lambda$ & wavelength of the band filter; b1--b3: $4.6$, $9.3$, $18.6$~mm & \S\ref{sec:tspdata} \\
$\langle\mathbf u\rangle_h$ & layer velocity: wall-parallel velocity averaged from the wall to $h$ & \eqref{eq:depth} \\
$\langle u\rangle_h$ & streamwise component of the layer velocity & \eqref{eq:depth} \\
$h$ & effective depth of a band: the $h$ for which \eqref{eq:depth} holds & \eqref{eq:depth} \\
$y_b$ & level of a band: the height where $u(x_r, y) = 0$ & \S\ref{sec:after} \\
$x_r$ & zero of the mean celerity of a band & \S\ref{sec:after} \\
$X_R$ & mean reattachment next to the wall, from the LPT, $40.8$~mm & \S\ref{sec:tspdata} \\
$\ell_p$ & pressure viscous length $\nu/u_p$, $u_p = (\nu\,\mathrm{d}p/\mathrm{d}x/\rho)^{1/3}$ & \S\ref{sec:rate} \\
\multicolumn{3}{l}{\emph{rates and fractions}} \\
$\gamma_{\rm pu}$ & forward-flow fraction, $\mathrm{Prob}\{\UT > 0\}$ & \eqref{eq:gamma} \\
$\dot\rho$ & rate of repulsion/attraction of a material surface & \eqref{eq:sadr} \\
$\dot\rho_T$ & thermal rate of repulsion/attraction, $-\nabla_\parallel\cdot\mathbf U_T \propto v(h)/h$ & \eqref{eq:repulsion} \\
$\Lambda_{t_\mathrm{w}}$ & rate accumulated along the paths of $\mathbf U_T$ over a positive window $t_\mathrm{w}$ & \eqref{eq:lambda} \\
\hline
\end{tabular}
\end{center}}
\caption{Symbols of the celerity and of its reading over the recirculation.}
\label{tab:nomenclature}
\end{table}

\section{A linear model of the thermal record of a wall-stress pattern}\label{app:memory}

This appendix gives the model quoted in \S\ref{sec:before}. It asks how the celerity of the thermal record of a stress pattern compares with that of the pattern, and how the ratio depends on the Prandtl number, on the wall condition and on the scale. It uses no measured celerity.

\emph{Assumptions.} The temperature is a passive scalar, the perturbations are small and the model is linear in them. The flow is reduced to the streamwise and wall-normal directions. All quantities are in wall units, temperatures in $\theta_\tau = q_w/(\rho c_p \utau)$. The flow is at zero pressure gradient and the thermal layer is developed.

\emph{Mean profiles.} The mean velocity $U(y)$ and temperature $\Theta(y)$ follow from a constant total stress and heat flux, $(1 + \nu_t)\,\mathrm{d}U/\mathrm{d}y = 1$ and $(\Pran^{-1} + \alpha_t)\,\mathrm{d}\Theta/\mathrm{d}y = 1$, with $\nu_t = \ell_m^2\,\mathrm{d}U/\mathrm{d}y$, $\ell_m = \kappa y\,[1 - \exp(-y/A)]$, $\kappa = 0.41$, $A = 26$, and $\alpha_t = \nu_t/0.85$.

\emph{Stress pattern.} Next to the wall the streamwise velocity fluctuation grows with slope $s(x,t)$, the stress fluctuation, and fades away from it,
\begin{equation}
u' = s\,y\,\mathrm{e}^{-y/y_d}, \qquad v' = -\frac{\partial s}{\partial x}\int_0^y y'\,\mathrm{e}^{-y'/y_d}\,\mathrm{d}y', \qquad y_d = 10,
\label{eq:app_u}
\end{equation}
so that $v'$ grows as $y^2/2$ at the wall.

\emph{Temperature.} The fluctuation $\theta$ is advected by $U$, diffused, and fed by $v'$ across the mean gradient,
\begin{equation}
\frac{\partial \theta}{\partial t} + U\frac{\partial \theta}{\partial x}
= \frac{\partial}{\partial y}\left[\left(\frac{1}{\Pran} + \alpha_t\right)\frac{\partial \theta}{\partial y}\right]
- v'\,\frac{\mathrm{d}\Theta}{\mathrm{d}y},
\label{eq:app_theta}
\end{equation}
with $\theta \to 0$ far from the wall. Three wall conditions are considered: constant heat flux, $\partial\theta/\partial y = 0$, whose record is $\theta(0)$; constant temperature, $\theta(0) = 0$, whose record is the wall heat flux; and a conjugate wall, a paint layer of thickness $d$ and diffusivity $\alpha_s$ on a constant-flux heater, whose record is $\theta(0)$. For a mode $\exp[\mathrm{i}(kx - \omega t)]$ the paint gives the condition
\begin{equation}
\frac{1}{\Pran}\frac{\partial\hat\theta}{\partial y}\bigg|_0 = \frac{k_s}{k_f\,\Pran}\,\gamma\tanh(\gamma d)\,\hat\theta(0), \qquad
\gamma^2 = k^2 - \frac{\mathrm{i}\,\omega}{\alpha_s}, \qquad
\frac{k_s}{k_f} = e\,(\Pran\,\alpha_s)^{1/2},
\label{eq:app_robin}
\end{equation}
with $e$ the ratio of the effusivities of paint and water: $e \to 0$ is the constant-flux wall and $e \to \infty$ the isothermal one. Here $d = 240\,\mu$m $= 11.2$, $\alpha_s = 10^{-7}$~m$^2$\,s$^{-1}$ $= 0.097$, and $e = 0.2$ to $0.8$.

\emph{Transfer function and spectrum.} Each mode of \eqref{eq:app_theta} is independent; the ratio of the record to $\hat s$ is the transfer function $H(k,\omega)$ of the wall, a low-pass filter in $\omega$: the memory of the wall. Each band of the stress travels at $U_c = 10.2$ and decorrelates exponentially with a life $T$,
\begin{equation}
E_s(k,\omega) = G^2(k)\,\frac{1}{\pi T}\,\frac{1}{(\omega - U_c k)^2 + T^{-2}}, \qquad
E_\theta = |H|^2\,E_s,
\label{eq:app_spec}
\end{equation}
with $G$ a log-Gabor filter centred on $2\pi/\lambda$, $\sigma = 0.55$. The celerity of a band is its energy-weighted phase speed, $c = \iint E\,(\omega/k)\,\mathrm{d}\omega\,\mathrm{d}k / \iint E\,\mathrm{d}\omega\,\mathrm{d}k$; the ratio $r = c_\theta/c_s$ compares the record with the stress. A frozen pattern, $T \to \infty$, gives $r = 1$: the record trails the stress by a fixed distance. A finite life spreads the energy over frequencies of width $1/T$, the filter favours the lower ones, and $r < 1$.

\emph{Numerics.} Equation~\eqref{eq:app_theta} is discretised in $0 \le y \le 40$ with $1500$ points, second-order finite volumes; each band uses $21$ wavenumbers and $200$ to $401$ frequencies around $U_c k$. Doubling the points, or extending the domain to $y = 60$, changes $r$ in the fourth decimal; the frozen pattern returns $r = 1$ to six decimals.

\begin{table}
\caption{Ratio $r$ of the celerity of the record to that of the stress, energy weighted, $\lambda^+ = 214$, $\Pran = 7.2$, for lives $T^+$; last column, the exponent of $r$ in $\Pran$ between $1$ and $54$ at $T^+ = 40$.}
\label{tab:app_memory}
\begin{ruledtabular}
\begin{tabular}{lccccc}
wall & $T^+ = 20$ & $40$ & $80$ & $160$ & exponent \\
\hline
constant heat flux      & $0.292$ & $0.328$ & $0.373$ & $0.439$ & $-0.46$ \\
conjugate, $e = 0.2$    & $0.297$ & $0.334$ & $0.383$ & $0.452$ & $-0.47$ \\
conjugate, $e = 0.4$    & $0.299$ & $0.337$ & $0.387$ & $0.458$ & $-0.47$ \\
conjugate, $e = 0.8$    & $0.298$ & $0.339$ & $0.391$ & $0.464$ & $-0.47$ \\
constant temperature    & $0.467$ & $0.532$ & $0.612$ & $0.705$ & $-0.34$ \\
\end{tabular}
\end{ruledtabular}
\end{table}

\emph{Results.} The Prandtl number enters as a power law (table~\ref{tab:app_memory}): the exponent is close to $-1/2$ under constant heat flux and to $-1/3$ at constant temperature, the values of \citet{hetsroni2004}, and changes little with the life. The conjugate wall stays within three per cent of the constant-flux one for $\lambda^+ = 214$--$866$ and lives of $10$ to $160$, five at most, with the same exponent within $0.015$: the paint, whose effusivity is below that of water, behaves as a constant-flux wall. The ratio depends on the scale: at $\Pran = 7.2$, constant flux and $T^+ = 40$, it grows by $26$ per cent from $\lambda^+ = 214$ to $433$, while on the two finer bands the data give nearly the same $\CT$ (\S\ref{sec:before}). The model explains why the record is slower than the stress and how this depends on the Prandtl number and on the wall condition; it does not explain why one factor serves several scales.

\begin{acknowledgments}
	MM gratefully acknowledges Dr. Christian Klein, Dr. Marco Costantini, Dr. Andreas Schröder and the Dept. of Experimental Methods of the DLR Institute of Aerodynamics and Flow Technology for the meaningful discussions and continuous support developed in these years of fruitful collaboration.
	
	MM also gratefully acknowledges Dr. Marco Costantini, Dr. Daniel Schanz and Dr. Andreas Schröder (Dept. of Experimental Methods of the DLR Institute of Aerodynamics and Flow Technology) as well as Dr. Tobias Knopp and Dr. Cornelia Grabe ($C^2A^2S^2E$ Department, Center for Computer Applications in AeroSpace Science and Engineering, DLR Institute of Aerodynamics and Flow Technology) for providing the TSP, STB and RANS datasets of the Backward Facing Ramps examined in this study.

	During the preparation of this work the author used Claude (Opus 5.5) to support in writing scripts for the analysis, and in drafting, shortening and editing the text. 
	After using this tool, the author reviewed and edited the content as needed and takes full responsibility for the accuracy and integrity of the content.

This research received no specific grant from any funding agency in the public, commercial, or not-for-profit sectors. It was a curiosity-driven study conducted using institutional internal resources from CNR-INM. 

The TSP, STB and RANS datasets of the Backward Facing Ramps examined in this study were obtained within the framework of the DLR ADaMant project, financially supported by the German Federal Ministry for Economic Affairs and Energy.
\end{acknowledgments}

\section*{Data availability}
The TSP datasets are those of \citet{costantini2026ramp}. The tracking outputs and every other element cited in the paper are available from the author on reasonable request. 

\bibliographystyle{apsrev4-2}
\bibliography{refs}

@article{balasubramanian2023direct,
  author  = {Balasubramanian, A. G. and Guastoni, L. and Schlatter, P. and Vinuesa, R.},
  title   = {Direct numerical simulation of a zero-pressure-gradient turbulent boundary layer with passive scalars up to {P}randtl number {$Pr = 6$}},
  journal = {Journal of Fluid Mechanics},
  volume  = {974},
  pages   = {A49},
  year    = {2023},
  doi = {10.1017/jfm.2023.803}
}

@article{chong1990,
	author  = {Chong, M. S. and Perry, A. E. and Cantwell, B. J.},
	title   = {A general classification of three-dimensional flow fields},
	journal = {Physics of Fluids A},
	volume  = {2},
	pages   = {765--777},
	year    = {1990},
	doi     = {10.1063/1.857730}
}

@article{costantini2021,
	AUTHOR = {Costantini, Marco and Henne, Ulrich and Klein, Christian and Miozzi, Massimo},
	TITLE = {Skin-Friction-Based Identification of the Critical Lines in a Transonic, High Reynolds Number Flow via Temperature-Sensitive Paint},
	JOURNAL = {Sensors},
	VOLUME = {21},
	YEAR = {2021},
	NUMBER = {15},
	ARTICLE-NUMBER = {5106},
	PubMedID = {34372345},
	ISSN = {1424-8220},
	DOI = {10.3390/s21155106}
}

@inproceedings{costantini2023,
	author    = {M. Costantini and D. Schanz and R. Geisler and A. Schröder and T. Knopp and C. Dormoy and C. Grabe and M. Miozzi
	},
	title     = {Experimental and numerical study of geometry-induced separation of a turbulent boundary layer},
	booktitle = {Deutscher Luft- und Raumfahrtkongress (DLRK 2023)},
	year      = {2023},
	address   = {Stoccarda, Germania},
	month     = {Settembre},
	url       = {https://elib.dlr.de/199959/}
}

@article{costantini2026ramp,
	title = {Study of ramp-induced turbulent boundary layer separation and reattachment via temperature-sensitive paint and Lagrangian particle tracking},
	journal = {Experimental Thermal and Fluid Science},
	volume = {179},
	pages = {111822},
	year = {2026},
	doi = {https://doi.org/10.1016/j.expthermflusci.2026.111822},
	author = {Marco Costantini and Christian Klein and Andrea {De Vincenzo} and Reinhard Geisler and Philipp Godbersen and Jonathan Lemarechal and Daniel Schanz and Andreas Schröder and Tobias Knopp and Cornelia Grabe and Stephan Sattler and Massimo Miozzi},
}

@article{cui2024variability,
	author  = {Cui, G. and Jacobi, I.},
	title   = {Variability of convection velocities and structure inclination angles in wall-bounded turbulence},
	journal = {Journal of Fluid Mechanics},
	volume  = {989},
	pages   = {A16},
	year    = {2024},
	doi     = {10.1017/jfm.2024.518}
}

@Article{         delalamo2009,
	author        = {Del \'{A}lamo,J. C. and Jim\'{e}nez,J.},
	year          = {2009},
	title         = {Estimation of turbulent convection velocities and
	corrections to {T}aylor's approximation},
	journal       = {Journal of Fluid Mechanics},
	volume        = {640},
	pages         = {5-26},
	doi = {10.1017/S0022112009991029}
}

@book{delery2013,
	author    = {D{\'e}lery, J.},
	title     = {Three-dimensional Separated Flow Topology: Critical Points, Separation Lines and Vortical Structures},
	publisher = {ISTE and Wiley},
	address   = {London and Hoboken},
	year      = {2013},
	doi     = {10.1002/9781118578544}
}

@article{driver1987,
	author  = {Driver, D. M. and Seegmiller, H. L. and Marvin, J. G.},
	title   = {Time-dependent behavior of a reattaching shear layer},
	journal = {AIAA Journal},
	volume  = {25},
	pages   = {914--919},
	year    = {1987},
	doi     = {10.2514/3.9722}
}

@article{eaton1981,
	author  = {Eaton, J. K. and Johnston, J. P.},
	title   = {A review of research on subsonic turbulent flow reattachment},
	journal = {AIAA Journal},
	volume  = {19},
	pages   = {1093--1100},
	year    = {1981},
	doi     = {10.2514/3.60048}
}

@article{eckelmann1974,
	author    = {Eckelmann, Helmut},
	title     = {The structure of the viscous sublayer and the adjacent wall region in a turbulent channel flow},
	journal   = {Journal of Fluid Mechanics},
	year      = {1974},
	volume    = {65},
	number    = {3},
	pages     = {439--459},
	doi       = {10.1017/S0022112074001479},
	publisher = {Cambridge University Press}
}

@article{foroozan2025instantaneous,
	title = {Resolving convective velocities of turbulent boundary layer-induced convective heat transfer fluctuations at the wall},
	author = {Foroozan, Firoozeh and Ianiro, Andrea and Discetti, Stefano and Baars, Woutijn J.},
	journal = {Physical Review Fluids},
	volume = {10},
	issue = {9},
	pages = {094904},
	numpages = {19},
	year = {2025},
	month = {Sep},
	publisher = {American Physical Society},
	doi = {10.1103/bs9l-bhqz},
}

@article{haller2004exact,
  author  = {Haller, G.},
  title   = {Exact theory of unsteady separation for two-dimensional flows},
  journal = {Journal of Fluid Mechanics},
  volume  = {512},
  pages   = {257--311},
  year    = {2004},
  doi = {10.1017/s0022112004009929}
}

@article{hetsroni2004,
  author  = {Hetsroni, G. and Tiselj, I. and Bergant, R. and Mosyak, A. and Pogrebnyak, E.},
  title   = {Convection velocity of temperature fluctuations in a turbulent flume},
  journal = {Journal of Heat Transfer},
  volume  = {126},
  number  = {5},
  pages   = {843--848},
  year    = {2004},
  doi = {10.1115/1.1797032}
}

@article{hosseini2017finite,
	title={Finite differences in forward and inverse imaging problems: MaxPol design},
	author={Hosseini, Mahdi S. and Plataniotis, Konstantinos N.},
	journal={SIAM Journal on Imaging Sciences},
	volume={10},
	number={4},
	pages={1963--1996},
	year={2017},
	publisher={SIAM},
	doi={10.1137/17m1118452}
}

@article{hutchins2007evidence,
  author  = {Hutchins, N. and Marusic, I.},
  title   = {Evidence of very long meandering features in the logarithmic region
             of turbulent boundary layers},
  journal = {Journal of Fluid Mechanics},
  volume  = {579},
  pages   = {1--28},
  year    = {2007},
  doi = {10.1017/s0022112006003946}
}

@article{hutchins2011three,
	author  = {Hutchins, N. and Monty, J. P. and Ganapathisubramani, B. and Ng, H. C. H. and Marusic, I.},
	title   = {Three-dimensional conditional structure of a high-{R}eynolds-number turbulent boundary layer},
	journal = {J. Fluid Mech.},
	volume  = {673},
	pages   = {255--285},
	year    = {2011},
	doi     = {10.1017/S0022112010006245}
}

@article{kim1993,
  author  = {Kim, J. and Hussain, F.},
  title   = {Propagation velocity of perturbations in turbulent channel flow},
  journal = {Physics of Fluids A},
  volume  = {5},
  number  = {3},
  pages   = {695--706},
  year    = {1993},
  doi = {10.1063/1.858653}
}

@article{kim2023interpretable,
  author  = {Kim, H. and Kim, J. and Lee, C.},
  title   = {Interpretable deep learning for prediction of {P}randtl number effect in turbulent heat transfer},
  journal = {Journal of Fluid Mechanics},
  volume  = {955},
  pages   = {A14},
  year    = {2023},
  doi = {10.1017/jfm.2022.1069}
}

@article{kiya1983,
	author  = {Kiya, M. and Sasaki, K.},
	title   = {Structure of a turbulent separation bubble},
	journal = {Journal of Fluid Mechanics},
	volume  = {137},
	pages   = {83--113},
	year    = {1983},
	doi     = {10.1017/S002211208300230X}
}

@article{kong2000direct,
  author  = {Kong, H. and Choi, H. and Lee, J. S.},
  title   = {Direct numerical simulation of turbulent thermal boundary layers},
  journal = {Physics of Fluids},
  volume  = {12},
  number  = {10},
  pages   = {2555--2568},
  year    = {2000},
  doi = {10.1063/1.1287912}
}

@article{le1997,
	author  = {Le, H. and Moin, P. and Kim, J.},
	title   = {Direct numerical simulation of turbulent flow over a backward-facing step},
	journal = {Journal of Fluid Mechanics},
	volume  = {330},
	pages   = {349--374},
	year    = {1997},
	doi     = {10.1017/S0022112096003941}
}

@inproceedings{lighthill1963,
	author = {Lighthill, M. J.},
	title = {Attachment and separation in three-dimensional flows.},
	booktitle = {Laminar Boundary Layer Theory},
	year={1963},
	chapter = {Sect. II 2.6},
	editor = {Rosenhead, L.},
	publisher = {Oxford University Press},
	pages = {72–-82},
}

@InBook{          liu2021a,
	author        = "Liu, T. and Sullivan, J.P. and Asai, K. and Klein, C. and
	Egami, Y.",
	title         = "Applications of TSP",
	booktitle     = "Pressure and Temperature Sensitive Paints",
	year          = "2021",
	publisher     = "Springer International Publishing",
	address       = "Cham",
	pages         = "345--398",
	doi           = "10.1007/978-3-030-68056-5_10"
}

@article{liu2024,
  author  = {Liu, T. and Chen, T. and Miozzi, M.},
  title   = {Correlation between skin friction and enstrophy convection velocity in near-wall turbulence},
  journal = {European Journal of Mechanics B/Fluids},
  volume  = {104},
  pages   = {224--230},
  year    = {2024},
  doi = {10.1016/j.euromechflu.2023.12.009}
}

@article{mckeon2010critical,
  author  = {McKeon, B. J. and Sharma, A. S.},
  title   = {A critical-layer framework for turbulent pipe flow},
  journal = {Journal of Fluid Mechanics},
  volume  = {658},
  pages   = {336--382},
  year    = {2010},
  doi     = {10.1017/S002211201000176X}
}

@inproceedings{miozzi2004particle,
	author    = {Miozzi, Massimo},
	title     = {Particle image velocimetry using feature tracking and Delaunay tessellation},
	booktitle = {Proceedings of the 12th International Symposium on Applications of Laser Techniques to Fluid Mechanics},
	venue     = {Lisbon, Portugal},
	location  = {Lisbon, Portugal},
	date      = {2004-07-12/2004-07-15},
	year      = {2004},
	DOI       = {https://doi.org/10.5281/zenodo.23234387}
}

@InProceedings{miozzi2005,
	title         = {Accuracy of {C1} natural neighbors interpolation of feature
	tracking data and vorticity measurements},
	author        = {Miozzi, M},
	booktitle     = {6th International Symposium on Particle Image
	Velocimetry},
	year          = {2005},
	address       = {Caltech, Pasadena, CA (USA)}
}

@article{miozzi2019,
  author  = {Miozzi, M. and Capone, A. and Costantini, M. and Fratto, L. and Klein, C. and Di Felice, F.},
  title   = {Skin friction and coherent structures within a laminar separation bubble},
  journal = {Experiments in Fluids},
  volume  = {60},
  pages   = {13},
  year    = {2019},
  doi = {10.1007/s00348-018-2651-8}
}

@article{miozzi2020,
  author  = {Miozzi, M. and Di Felice, F. and Klein, C. and Costantini, M.},
  title   = {Taylor hypothesis applied to direct measurement of skin friction using data from temperature sensitive paint},
  journal = {Experimental Thermal and Fluid Science},
  volume  = {110},
  pages   = {109913},
  year    = {2020},
  doi = {10.1016/j.expthermflusci.2019.109913}
}

@article{miozzi2024,
  author  = {Miozzi, M. and Schr{\"o}der, A. and Schanz, D. and Willert, C. E. and Klein, C. and Lemarechal, J.},
  title   = {Skin-friction from temperature and velocity data around a wall-mounted cube},
  journal = {Experiments in Fluids},
  volume  = {65},
  pages   = {156},
  year    = {2024},
  doi = {10.1007/s00348-024-03881-2}
}

@article{miozzi2026part1,
	author  = {Miozzi, M.},
	title   = {The celerity of wall footprints: stress and pressure as multiscale signatures of wall turbulence},
	journal = {arXiv:2612.04277v2},
	year    = {2026},
	DOI		= {10.48550/arXiv.2612.04277},
	note = {submitted}
}

@article{miozzi2026part3,
	author  = {Miozzi, M.},
	title   = {Tracking the multiscale celerity of turbulent wall footprints},
	journal = {arXiv.2611.35204},
	year    = {2026},
	DOI = {10.48550/arXiv.2611.35204},
	note    = {submitted}
}

@misc{movie1_2026,
	author = {{Movie 1}},
	note = {See the ancillary file Movie1.mp4 of this arXiv record for the tracking of the temperature footprint of the AdaMant Backward Facing Ramp at $\Rey = 1.2\times10^6$. Left: Evolution of the temperature fluctuations before and after the ramp. The onset of a reverse flow region is clearly observable looking at the upstream and downstream displacement direction of the temperature fluctuations around $x = 40$~mm. Right: Tracking of the temperature fluctuations. Evidence of the reverse flow is now associated to the onset of a series of critical points, saddles and sources, whose connection defines the reattachment manifold.}
}

@article{na1998, 
	title={Direct numerical simulation of a separated turbulent boundary layer}, 
	volume={374}, 
	DOI={10.1017/S002211209800189X}, 
	journal={Journal of Fluid Mechanics}, 
	author={Na, Y. and Moin, P.}, 
	year={1998}, 
	pages={379–405}
}

@inproceedings{prandtl1904,
  author    = {Prandtl, L.},
  title     = {{\"U}ber {F}l{\"u}ssigkeitsbewegung bei sehr kleiner {R}eibung},
  booktitle = {Verhandlungen des {III}. {I}nternationalen {M}athematiker-{K}ongresses, {H}eidelberg, 1904},
  pages     = {484--491},
  publisher = {Teubner},
  address   = {Leipzig},
  year      = {1904}
}

@article{renard2015,
  author  = {Renard, N. and Deck, S.},
  title   = {On the scale-dependent turbulent convection velocity in a spatially developing flat plate turbulent boundary layer at {R}eynolds number {$Re_\theta = 13\,000$}},
  journal = {Journal of Fluid Mechanics},
  volume  = {775},
  pages   = {105--148},
  year    = {2015},
  doi = {10.1017/jfm.2015.290}
}

@inproceedings{sadr2024turbulent,
  author    = {Sadr, M. and V{\'e}tel, J.},
  title     = {Turbulent separation detection based on a {L}agrangian approach},
  booktitle = {13th International Symposium on Turbulence and Shear Flow Phenomena (TSFP13)},
  address   = {Montreal, Canada},
  year      = {2024}
}

@article{santhosh2023spike,
  author  = {Santhosh, S. and Qin, H. and Klose, B. F. and Jacobs, G. B. and V{\'e}tel, J. and Serra, M.},
  title   = {Spike formation theory in three-dimensional flow separation},
  journal = {Journal of Fluid Mechanics},
  volume  = {969},
  pages   = {A25},
  year    = {2023},
  doi = {10.1017/jfm.2023.559}
}

@article{schanz2016,
  author  = {Schanz, D. and Gesemann, S. and Schr{\"o}der, A.},
  title   = {{Shake-The-Box}: {L}agrangian particle tracking at high particle image densities},
  journal = {Experiments in Fluids},
  volume  = {57},
  number  = {5},
  pages   = {70},
  year    = {2016},
  doi     = {10.1007/s00348-016-2157-1}
}

@article{serra2018exact,
  author  = {Serra, M. and V{\'e}tel, J. and Haller, G.},
  title   = {Exact theory of material spike formation in flow separation},
  journal = {Journal of Fluid Mechanics},
  volume  = {845},
  pages   = {51--92},
  year    = {2018},
  doi = {10.1017/jfm.2018.206}
}

@article{serra2020material,
  author  = {Serra, M. and Crouzat, S. and Simon, G. and V{\'e}tel, J. and Haller, G.},
  title   = {Material spike formation in highly unsteady separated flows},
  journal = {Journal of Fluid Mechanics},
  volume  = {883},
  pages   = {A30},
  year    = {2020},
  doi = {10.1017/jfm.2019.876}
}

@article{simpson1989,
	author  = {Simpson, R. L.},
	title   = {Turbulent boundary-layer separation},
	journal = {Annual Review of Fluid Mechanics},
	volume  = {21},
	pages   = {205--234},
	year    = {1989},
	doi     = {10.1146/annurev.fl.21.010189.001225},
}

@article{stanislas2008,
  author  = {Stanislas, M. and Okamoto, K. and K{\"a}hler, C. J. and Westerweel, J. and Scarano, F.},
  title   = {Main results of the third international {PIV} {C}hallenge},
  journal = {Experiments in Fluids},
  volume  = {45},
  number  = {1},
  pages   = {27--71},
  year    = {2008},
  doi     = {10.1007/s00348-008-0462-z}
}

@article{stratford1959,
	author  = {Stratford, B. S.},
	title   = {The prediction of separation of the turbulent boundary layer},
	journal = {Journal of Fluid Mechanics},
	volume  = {5},
	number  = {1},
	pages   = {1--16},
	year    = {1959},
	doi     = {10.1017/S0022112059000015}
}

@article{surana2006,
  author  = {Surana, A. and Grunberg, O. and Haller, G.},
  title   = {Exact theory of three-dimensional flow separation. {P}art 1. {S}teady separation},
  journal = {Journal of Fluid Mechanics},
  volume  = {564},
  pages   = {57--103},
  year    = {2006},
  doi = {10.1017/s0022112006001200}
}

@article{surana2008exact,
  author  = {Surana, A. and Jacobs, G. B. and Grunberg, O. and Haller, G.},
  title   = {An exact theory of three-dimensional fixed separation in unsteady flows},
  journal = {Physics of Fluids},
  volume  = {20},
  pages   = {107101},
  year    = {2008},
  doi     = {10.1063/1.2988321}
}

@article{taifour2016, 
	title={Unsteadiness in a large turbulent separation bubble}, 
	volume={799}, 
	DOI={10.1017/jfm.2016.377}, 
	journal={Journal of Fluid Mechanics}, 
	author={Mohammed-Taifour, Abdelouahab and Weiss, Julien}, 
	year={2016}, 
	pages={383–412}
}

@article{thielicke2014,
	author  = {Thielicke, W. and Stamhuis, E. J.},
	title   = {{PIVlab} -- Towards user-friendly, affordable and accurate digital particle image velocimetry in {MATLAB}},
	journal = {Journal of Open Research Software},
	volume  = {2},
	number  = {1},
	pages   = {e30},
	year    = {2014},
	doi     = {10.5334/jors.bl}
}

@article{tobak1982,
	author  = {Tobak, M. and Peake, D. J.},
	title   = {Topology of three-dimensional separated flows},
	journal = {Annual Review of Fluid Mechanics},
	volume  = {14},
	pages   = {61--85},
	year    = {1982},
	doi     = {10.1146/annurev.fl.14.010182.000425}
}

@book{townsend1976,
	author    = {Townsend, A. A.},
	title     = {The Structure of Turbulent Shear Flow},
	edition   = {2nd},
	publisher = {Cambridge University Press},
	year      = {1976},
	DOI		  = {10.1017/S0022112056210366}
}

@phdthesis{xia2023thesis,
	author  = {Xia, Yu},
	title   = {Exploring the Similarity between Velocity and Temperature Fluctuations in Turbulent Boundary Layers with Forced Convection},
	school  = {The University of Melbourne},
	year    = {2023}
}

@article{xia2026unheated,
	author  = {Xia, Yu and Abu Rowin, Wagih and Marusic, Ivan and Hutchins, Nicholas},
	title   = {An improved predictive model for forced-convective heat transfer of turbulent boundary layers with unheated length},
	journal = {International Journal of Heat and Fluid Flow},
	volume  = {121},
	pages   = {110463},
	year    = {2026},
	doi     = {10.1016/j.ijheatfluidflow.2026.110463}
}

\end{document}